\documentclass[11pt]{article}

\usepackage[T1]{fontenc}
\usepackage[utf8]{inputenc}
\usepackage[a4paper,hmargin=26mm,vmargin=25mm]{geometry}
\usepackage{amsmath,amssymb,amsthm,mathtools}
\usepackage{newtxtext,newtxmath}
\usepackage{aliascnt}
\usepackage{authblk,microtype,enumitem,needspace}
\usepackage{xcolor}
\usepackage[most]{tcolorbox}
\usepackage{tikz}
\usetikzlibrary{positioning,arrows.meta,calc}
\usepackage{float}
\usepackage[font=small,labelfont=bf,labelsep=period]{caption}
\usepackage{titlesec}
\usepackage{placeins}
\usepackage[toc]{multitoc}

\allowdisplaybreaks[1]

\definecolor{cmpsectionrule}{HTML}{B9A6C4}
\titleformat{\section}[hang]
  {\normalfont\large\bfseries}{\thesection.}{0.72em}{}
  [\vspace{2pt}\color{cmpsectionrule}\titlerule]
\titleformat{\subsection}[hang]
  {\normalfont\normalsize\bfseries}{\thesubsection.}{0.68em}{}
\titlespacing*{\section}{0pt}{4.0ex plus 1.0ex minus .3ex}{1.9ex plus .3ex}
\titlespacing*{\subsection}{0pt}{3.0ex plus .6ex minus .2ex}{1.25ex plus .2ex}
\setlist[itemize]{topsep=4pt,itemsep=1.5pt,parsep=0pt}
\setlist[enumerate]{topsep=4pt,itemsep=1.5pt,parsep=0pt}

\definecolor{cmpthmframe}{HTML}{563A6E}    
\definecolor{cmpthmback}{HTML}{F0EAF5}     
\definecolor{cmppropframe}{HTML}{293F73}   
\definecolor{cmppropback}{HTML}{E9EEF8}    
\definecolor{cmplemmaframe}{HTML}{4C7185}  
\definecolor{cmplemmaback}{HTML}{EEF4F7}
\definecolor{cmpcorframe}{HTML}{347367}    
\definecolor{cmpcorback}{HTML}{ECF5F1}
\definecolor{cmpdefframe}{HTML}{3D7468}    
\definecolor{cmpdefback}{HTML}{EEF7F3}
\definecolor{cmpassframe}{HTML}{776386}    
\definecolor{cmpassback}{HTML}{F3F0F7}
\definecolor{cmpremarkframe}{HTML}{936D3D} 
\definecolor{cmpremarkback}{HTML}{FCF5E9}
\definecolor{cmpneutralframe}{HTML}{60758A}
\definecolor{cmpneutralback}{HTML}{EFF4F8}

\colorlet{paperpurple}{cmpthmframe}
\colorlet{paperpurpleframe}{cmpthmframe}
\colorlet{paperpurplefill}{cmpthmback}
\colorlet{papertheoremfill}{cmpthmback}
\colorlet{paperblue}{cmppropframe}
\colorlet{paperblueframe}{cmppropframe}
\colorlet{paperbluefill}{cmppropback}
\colorlet{paperbluealt}{cmplemmaframe}
\colorlet{paperbluealtframe}{cmplemmaframe}
\colorlet{paperbluealtfill}{cmplemmaback}
\colorlet{paperslate}{cmpcorframe}
\colorlet{paperslateframe}{cmpcorframe}
\colorlet{paperslatefill}{cmpcorback}
\colorlet{papergray}{cmpneutralframe}
\colorlet{papergrayframe}{cmpneutralframe}
\colorlet{papergrayfill}{cmpneutralback}
\colorlet{paperteal}{cmpcorframe}
\colorlet{papertealframe}{cmpcorframe}
\colorlet{papertealfill}{cmpcorback}
\colorlet{papersage}{cmpdefframe}
\colorlet{paperborder}{cmpneutralframe}
\colorlet{paperremarkframe}{cmpremarkframe}
\colorlet{paperremarkfill}{cmpremarkback}
\definecolor{paperlink}{HTML}{0000CC}
\definecolor{papercite}{HTML}{0000CC}
\definecolor{paperurl}{HTML}{0000CC}

\usepackage[hypertexnames=false,colorlinks=true,
  linkcolor=paperlink,citecolor=papercite,urlcolor=paperurl]{hyperref}
\DeclareUrlCommand\path{\urlstyle{rm}}
\usepackage[capitalise,noabbrev,nameinlink]{cleveref}
\crefname{boxtheorem}{Theorem}{Theorems}
\Crefname{boxtheorem}{Theorem}{Theorems}
\crefname{boxproposition}{Proposition}{Propositions}
\Crefname{boxproposition}{Proposition}{Propositions}
\crefname{boxcorollary}{Corollary}{Corollaries}
\Crefname{boxcorollary}{Corollary}{Corollaries}
\crefname{boxlemma}{Lemma}{Lemmas}
\Crefname{boxlemma}{Lemma}{Lemmas}
\crefname{boxdefinition}{Definition}{Definitions}
\Crefname{boxdefinition}{Definition}{Definitions}
\crefname{boxassumption}{Assumption}{Assumptions}
\Crefname{boxassumption}{Assumption}{Assumptions}
\crefname{boxremark}{Remark}{Remarks}
\Crefname{boxremark}{Remark}{Remarks}

\newtheoremstyle{cmpthmstyle}
  {12pt plus 2pt minus 1pt}{9pt plus 2pt minus 1pt}
  {\itshape}{}{\bfseries}{.}{.6em}{}
\newtheoremstyle{cmpdefstyle}
  {10pt plus 2pt minus 1pt}{8pt plus 2pt minus 1pt}
  {\normalfont}{}{\bfseries}{.}{.6em}{}

\theoremstyle{cmpthmstyle}
\newtheorem{boxtheorem}{Theorem}[section]
\newaliascnt{boxproposition}{boxtheorem}
\newtheorem{boxproposition}[boxproposition]{Proposition}
\aliascntresetthe{boxproposition}
\newaliascnt{boxcorollary}{boxtheorem}
\newtheorem{boxcorollary}[boxcorollary]{Corollary}
\aliascntresetthe{boxcorollary}
\newaliascnt{boxlemma}{boxtheorem}
\newtheorem{boxlemma}[boxlemma]{Lemma}
\aliascntresetthe{boxlemma}

\theoremstyle{cmpdefstyle}
\newaliascnt{boxdefinition}{boxtheorem}

\aliascntresetthe{boxdefinition}
\newaliascnt{boxassumption}{boxtheorem}

\aliascntresetthe{boxassumption}
\newaliascnt{boxremark}{boxtheorem}

\aliascntresetthe{boxremark}
\theoremstyle{plain}

\newif\ifcmpdraftboxes
\cmpdraftboxestrue
\tcbset{
  cmpbase/.style={
    enhanced jigsaw,breakable,
    arc=1.15mm,outer arc=1.15mm,
    boxsep=0pt,left=3.05mm,right=3.05mm,
    top=2.05mm,bottom=2.05mm,
    before skip=11pt plus 2pt minus 2pt,
    after skip=11pt plus 2pt minus 2pt,
    opacityback=1,opacityframe=1,
    coltext=black,
    parbox=true
  },
  cmpthm/.style={
    cmpbase,colframe=cmpthmframe,colback=cmpthmback,
    boxrule=1.0pt,leftrule=3.5pt
  },
  cmpprop/.style={
    cmpbase,colframe=cmppropframe,colback=cmppropback,
    boxrule=0.88pt,leftrule=3.1pt
  },
  cmplemma/.style={
    cmpbase,colframe=cmplemmaframe,colback=cmplemmaback,
    boxrule=0.77pt,leftrule=2.6pt
  },
  cmpcor/.style={
    cmpbase,colframe=cmpcorframe,colback=cmpcorback,
    boxrule=0.8pt,leftrule=2.7pt
  },
  cmpdefinition/.style={
    cmpbase,colframe=cmpdefframe,colback=cmpdefback,
    boxrule=0.8pt,leftrule=2.7pt
  },
  cmpassumption/.style={
    cmpbase,colframe=cmpassframe,colback=cmpassback,
    boxrule=0.75pt,leftrule=2.5pt
  },
  cmpremark/.style={
    cmpbase,colframe=cmpremarkframe,colback=cmpremarkback,
    boxrule=0.75pt,leftrule=2.4pt
  }
}
\ifcmpdraftboxes
  \tcolorboxenvironment{boxtheorem}{cmpthm}
  \tcolorboxenvironment{boxproposition}{cmpprop}
  \tcolorboxenvironment{boxlemma}{cmplemma}
  \tcolorboxenvironment{boxcorollary}{cmpcor}
  \tcolorboxenvironment{boxdefinition}{cmpdefinition}
  \tcolorboxenvironment{boxassumption}{cmpassumption}
  \tcolorboxenvironment{boxremark}{cmpremark}
\fi

\tcbset{academicbox/.style={
  enhanced jigsaw,breakable,arc=1.15mm,outer arc=1.15mm,
  colback=cmpneutralback,colframe=cmpneutralframe,
  boxrule=.85pt,leftrule=3pt,coltext=black,
  boxsep=0pt,left=3.05mm,right=3.05mm,top=2mm,bottom=2mm,
  before skip=9pt,after skip=9pt}}

\newcommand{\N}{\mathcal N}
\newcommand{\M}{\mathcal M}
\DeclareMathOperator{\Tr}{Tr}

\DeclareMathOperator{\spec}{spec}
\DeclareMathOperator{\ran}{ran}
\DeclareMathOperator{\diag}{diag}

\hypersetup{bookmarksdepth=2}
\crefname{appendix}{Appendix}{Appendices}
\Crefname{appendix}{Appendix}{Appendices}

\usepackage{booktabs}
\newcommand{\C}{\mathbb C}
\newcommand{\F}{\mathbb F}

\newcommand{\ii}{\mathrm i}

\newcommand{\Sym}{\operatorname{Sym}}
\newcommand{\Err}{\mathcal E}
\newcommand{\ket}[1]{\lvert #1\rangle}
\newcommand{\bra}[1]{\langle #1\rvert}
\newcommand{\pr}[1]{\ket{#1}\!\bra{#1}}

\newcommand{\hsn}[1]{\lVert #1\rVert_{\mathrm F}}
\newcommand{\smin}{S_{\min}}
\newcommand{\EF}{E_{\mathrm F}}
\newcommand{\EC}{E_{\mathrm C}}

\newcommand{\flagset}{\mathcal T}
\newcommand{\HH}{\mathcal H}
\newcommand{\arx}[1]{\href{https://arxiv.org/abs/#1}{arXiv:#1}}

\hypersetup{pdfauthor={Kun Fang},pdftitle={Holevo nonadditivity: a five-qubit needle in a haystack},
 pdfsubject={An explicit channel of input dimension 25 and output dimension 30},
 pdfkeywords={quantum channel, Holevo information, entanglement of formation, sum of squares}}
\newcommand{\Weyl}{\mathcal W}
\newcommand{\herm}{\operatorname{Herm}}
\newcommand{\op}{\mathrm{op}}
\newcommand{\GAP}{\mathcal G}
\title{\vspace{0em}\LARGE\bfseries Holevo nonadditivity:
a five-qubit needle in a haystack}

\author{Kun Fang\thanks{kunfang@cuhk.edu.cn}}
\affil{School of Data Science, The Chinese University of Hong Kong, Shenzhen,\\
Guangdong 518172, China}
\date{\vspace{-.7em}\normalsize 12 December 2026}
\newcommand{\secref}[1]{\hyperref[#1]{Sec.~\ref*{#1}}}
\newcommand{\appref}[1]{\hyperref[#1]{App.~\ref*{#1}}}
\newcommand{\stepref}[1]{\hyperref[#1]{\textbf{Sec.~\ref*{#1}}}}
\begin{document}
\maketitle\vspace{-.9em}
\begin{abstract}
The longstanding search for a small, explicit quantum channel that
exhibits nonadditivity of the Holevo information is often likened to
looking for a needle in a haystack. We construct such a channel with
input dimension $25$ and output dimension $30$, so each register fits
in five qubits. To our knowledge, no earlier explicit example has both
registers this small.
We use the symmetry of the channel to reduce the problem to a
comparison of minimum output entropies. For two uses, we obtain an
upper bound by exhibiting a maximally entangled input. For one use,
we bound the entropy of each branch from below by a degree-five polynomial
in its output eigenvalues. We then use a sum-of-squares certificate,
verified in exact arithmetic, to bound the average of these polynomials
uniformly over all pure inputs. This yields
a nonadditivity gap of at least $0.00595$ bits.
\end{abstract}

\begingroup
\small
\setlength{\columnsep}{1.9em}
\hyphenpenalty=10000
\hypersetup{linktoc=all,linkcolor=paperblue}
\pdfbookmark[1]{\contentsname}{contents}
\tableofcontents
\endgroup

\Needspace{5\baselineskip}
\section{Introduction}\label{intro}
Nonadditivity in quantum information theory often signals an advantage
of entanglement. A central example is the Holevo information $\chi$,
which gives the optimal rate of classical communication over a quantum
channel with product inputs~\cite{Hol98,SW97}. Its nonadditivity means
that entangling inputs across channel uses can increase this rate.
Shor proved that the universal additivity conjectures for $\chi$,
minimum output entropy $\smin$ and entanglement of formation $\EF$ are
equivalent~\cite{Sho04}. Hastings disproved these conjectures
using high-dimensional random channels~\cite{Has09}.

The search for a small, explicit counterexample is like looking for
a needle in a haystack. To certify a two-use gain, we must find an
ensemble of entangled inputs whose Holevo information exceeds twice
the optimum over \emph{all} one-use ensembles. Computing this optimum and minimizing
output entropy are both NP-hard in general~\cite{BS07}.
AI-assisted work has yielded deterministic constructions~\cite{LW26,ZZCW26a}
and arbitrarily large two-use gaps for $\chi$~\cite{Wan26a,CLW26}
and $\smin$~\cite{SG26,ZCW26}. In recent preprints, Wang reports gains linear
in the number of qubits for channel pairs~\cite{Wan26b} and tensor squares~\cite{Wan26d},
as well as unbounded $\EF$ gaps for pairs of states~\cite{Wan26c}.
These results leave open whether one can certify a two-use gain for an
explicit channel with just a few qubits per register~\cite{Wu26,Zoo}.

We construct such a channel $\Phi$ with Stinespring isometry
$V\colon\C^{25}\to\C^{30}\otimes\C^{30}$.
Each of the three registers fits in five qubits. We prove that
\begin{align}
  \chi(\Phi^{\otimes2})-2\chi(\Phi)>0.00595714.
\end{align}
Weyl covariance gives exactly the same gap for the minimum output
entropy of $\Phi$ and the entanglement of formation of the normalized
projector $\gamma=VV^\dagger/25$ (\cref{thm}).

\subsection{Proof roadmap}\label{roadmap}

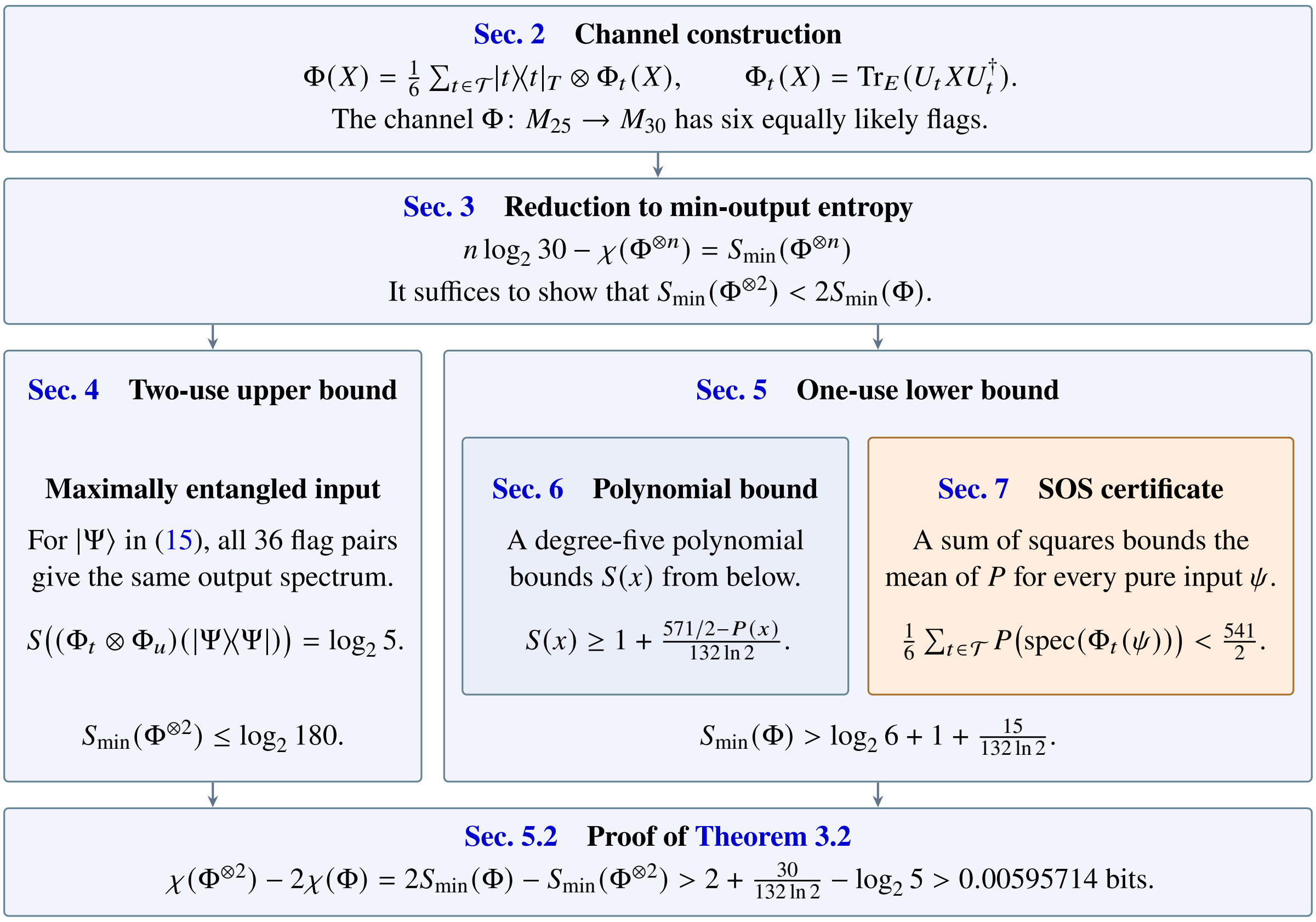
\begin{figure}[H]
\centering
\begin{tikzpicture}[node distance=3mm,
 box/.style={rounded corners=1.5pt,align=flush center,line width=.6pt,
 inner xsep=3pt,inner ysep=6pt,font=\small},
 analytic/.style={box,draw=cmplemmaframe!86,fill=cmppropback!70!cmplemmaback!70},
 branch/.style={analytic,panel=#1,minimum height=52mm},
 heading/.style={font=\small,anchor=base,inner sep=0pt,yshift=-17pt},
 bound/.style={font=\small,anchor=base,inner sep=0pt,yshift=13pt},
 check/.style={box,draw=cmpremarkframe!80!orange,fill=orange!13,minimum height=31mm},
 panel/.style={text width=\dimexpr#1\textwidth-6.6pt\relax},
 wide/.style={analytic,panel=1},
 flow/.style={draw=cmpneutralframe,line width=.75pt,-{Stealth[length=4pt,width=3.6pt]}}]
\node[wide] (cuts) at (0,0)
 {\stepref{construction}\quad\textbf{Channel construction}\\[2pt]
 $\Phi(X)=\frac16\sum_{t\in\flagset}\pr t_T\otimes\Phi_t(X),\qquad
 \Phi_t(X)=\Tr_E(U_t X U_t^\dagger)$.\\[2pt]
 The channel $\Phi\colon M_{25}\to M_{30}$ has six equally likely flags.};
\node[wide,below=of cuts] (orbit)
 {\stepref{reduction}\quad\textbf{Reduction to min-output entropy}\\[2pt]
 $n\log_2 30-\chi(\Phi^{\otimes n})=\smin(\Phi^{\otimes n})$\\[2pt]
 It suffices to show that $\smin(\Phi^{\otimes2})<2\smin(\Phi)$.};
\node[branch=.32,below=of orbit.south west,anchor=north west] (upper) {};
\node[branch=.664,below=of orbit.south east,anchor=north east] (lower) {};
\node[heading] at (upper.north) {\stepref{two}\quad\textbf{Two-use upper bound}};
\node[heading] at (lower.north) {\stepref{one}\quad\textbf{One-use lower bound}};
\newcommand{\proofstep}[3]{%
 \strut#1\\[5pt]
 \strut#2\strut\\[7pt]
 \mbox{$\vphantom{\frac{571/2-P(x)}{132\ln 2}}#3$.}}
\node[box,panel=.32] at (upper.center)
 {\proofstep{\textbf{Maximally entangled input}}
   {For $\ket\Psi$ in \eqref{signal}, all $36$ flag pairs give the same output spectrum.}
   {S\bigl((\Phi_t\otimes\Phi_u)(\pr\Psi)\bigr)=\log_2 5}};
\node[analytic,fill=cmppropback,minimum height=31mm,panel=.296,anchor=west] at ([xshift=.014\textwidth]lower.west)
 {\proofstep{\stepref{entropy-bound}\quad\textbf{Polynomial bound}}
   {A degree-five polynomial bounds $S(x)$ from below.}
   {S(x)\ge 1+\frac{571/2-P(x)}{132\ln 2}}};
\node[check,panel=.326,anchor=east] at ([xshift=-.014\textwidth]lower.east)
 {\proofstep{\stepref{sos}\quad\textbf{SOS certificate}}
   {A sum of squares bounds the mean~of $P$ for every pure input~$\psi$.}
   {\frac16\sum_{t\in\flagset}P\bigl(\spec(\Phi_t(\psi))\bigr)<\frac{541}{2}}};
\node[bound] at (upper.south) {$\smin(\Phi^{\otimes2})\le\log_2 180$.};
\node[bound] at (lower.south) {$\smin(\Phi)>\log_2 6+1+\frac{15}{132\ln 2}$.};
\node[wide,below=of upper.south west,anchor=north west] (proof)
 {\stepref{common-gap}\quad\textbf{Proof of \cref{thm}}\\[2pt]
 $\chi(\Phi^{\otimes2})-2\chi(\Phi)
 =2\smin(\Phi)-\smin(\Phi^{\otimes2})
 >2+\frac{30}{132\ln 2}-\log_2 5>0.00595714$ bits.};
\draw[flow] (cuts)--(orbit);
\foreach \branch in {upper,lower}{
  \draw[flow] (orbit.south -| \branch.north)--(\branch.north);
  \draw[flow] (\branch.south)--(proof.north -| \branch.south);
}
\end{tikzpicture}
\caption{Blue boxes show analytic steps. Orange marks the computer-assisted
verification in \secref{verification}. We use floating-point arithmetic to
find the SOS certificate and exact integer arithmetic to verify it.}
\label{fig:roadmap}
\end{figure}

\paragraph{Channel construction.}
The six points on the conic $a^2-2b^2=2$ over $\F_5$ label the six
branches of $\Phi$ (\secref{construction}). The channel chooses a
point $t$ uniformly, applies $U_t$ to split the input into two
five-dimensional systems, and returns the first system together with
the classical flag $t$. For a pure input $\psi$, write $\Phi_t(\psi)=\Phi_t(\pr\psi)$.
The output entropy is $\log_2 6$ plus the mean of the six branch entropies.

\paragraph{Reduction to minimum output entropy.}
In \secref{reduction} we take the Weyl orbit of a pure input minimizing
the output entropy of $\Phi^{\otimes n}$. Every signal attains this
minimum, and the average output is maximally mixed. Applying
$V^{\otimes n}$ to the same ensemble gives an optimal decomposition of
$\gamma^{\otimes n}$. Thus all three gaps in \cref{thm} reduce to
$2\smin(\Phi)-\smin(\Phi^{\otimes2})$.

\paragraph{Two-use upper bound.}
The left branch of \cref{fig:roadmap} requires only one input.
In \secref{two} we show that for the maximally entangled state
$\ket\Psi$ in \eqref{signal}, the conic forces the matrix $M$ in
\eqref{mixed} to have rank one for all $36$ flag pairs.
Each conditional output has five equal nonzero eigenvalues. Including
both flags gives $\smin(\Phi^{\otimes2})\le 2\log_2 6+\log_2 5=\log_2 180$.

\paragraph{One-use lower bound.}
The flag entropies cancel, so it suffices to show that the mean branch
entropy exceeds $\tfrac12\log_2 5$ for \emph{every} pure input $\psi$
(\secref{one}). Each branch can produce a pure output, so minimizing
the entropies separately gives zero. The crucial constraint is that
all six spectra arise from the \emph{same} input.

\paragraph{Polynomial bound.}
\Cref{scalar} bounds the entropy of a five-component spectrum $x$
from below by a degree-five polynomial. In \secref{entropy-bound} we
reduce the proof to ten line segments. Since $P(x)$ enters \eqref{simplex}
with a minus sign, we seek an upper bound on the average
$\bar P(\psi)=\frac16\sum_t P\bigl(\spec(\Phi_t(\psi))\bigr)$.
It suffices to show that $\bar P(\psi)<541/2$, since $571/2-541/2=15$
and $1+15/(132\ln 2)>\tfrac12\log_2 5$.

\paragraph{Sum-of-squares certificate.}
The spectral moments are traces of powers, so $541/2-\bar P(\psi)$
is a polynomial in $\psi$ and $\bar\psi$. Since $P$ has degree five,
we can express this difference as an expectation on $\psi^{\otimes5}$
(\secref{sos}). We split the expectation into two terms. The first
is at least $9\cdot10^{-5}$ by the matrix inequality \eqref{cert}.
By the partial transpose identity \eqref{pt-expectation}, the second
is the expectation of a positive operator on
$\psi^{\otimes4}\otimes\bar\psi$. Factoring both positive operators
gives the sum of two squared norms in \eqref{sosid}, proving
\cref{moment}.

\paragraph{Exact verification.}
The fifth tensor powers of the Weyl operators commute. Together with
rotation symmetry, this reduces \eqref{cert} from a matrix of order
$118\,755$ to $25$ blocks of order at most $195$. We scale and round
the candidate Gram factors to obtain a certificate that can be checked
independently by exact integer arithmetic (\appref{app:check}).
This gives a rigorous computer-assisted proof that requires no
assumptions about the convergence or precision of the numerical search.

\paragraph{Combining the bounds.}
Fix a pure input $\psi$ attaining $\smin(\Phi)$. Then
\begin{align}
 \smin(\Phi)-\log_2 6
 &=\frac16\sum_{t\in\flagset} S\bigl(\spec(\Phi_t(\psi))\bigr)
 \ge 1+\frac{571/2-\bar P(\psi)}{132\ln 2}
 >1+\frac{15}{132\ln 2},
 \tag{R1}\label{roadmap-single}\\
 \chi(\Phi^{\otimes2})-2\chi(\Phi)
 &=2\EF(\gamma)-\EF(\gamma^{\otimes2})
 =2\smin(\Phi)-\smin(\Phi^{\otimes2})\nonumber\\
 &\ge 2\bigl(\smin(\Phi)-\log_2 6\bigr)-\log_2 5
 >2+\frac{30}{132\ln 2}-\log_2 5\nonumber\\
 &=\frac5{22}\log_2 e-\log_2(5/4)>0.00595714.
 \tag{R2}\label{roadmap-gap}
\end{align}
In \eqref{roadmap-single} we average the six inequalities from
\cref{scalar} and apply \cref{moment} to the common input.
In~\eqref{roadmap-gap} we use \eqref{identity} for $n=1,2$, followed
by \cref{bell} and \eqref{roadmap-single}.

\subsection{Comparison with earlier constructions}\label{comparison}
How small can a channel exhibiting Holevo nonadditivity be?
\Cref{tab:literature} compares register sizes and certified gaps
for selected constructions with fixed output dimensions.

\begin{table}[H]
\centering
\caption{Register sizes and two-use gaps for the Holevo information $\chi$
and the minimum output von Neumann entropy $\smin$. We consider ordinary
tensor products of two channels (pair) or two copies of one channel (square).
Each register of dimension $d$ requires $\lceil\log_2 d\rceil$ qubits per
channel. Each gap is the total over both uses.}
\label{tab:literature}
\begingroup
\small
\setlength{\tabcolsep}{2.5pt}
\renewcommand{\arraystretch}{1.26}
\begin{tabular*}{\linewidth}{@{\extracolsep{\fill}}lccccr@{}}
\toprule
\textbf{Construction} & \textbf{Product} & \textbf{Quantity} & \textbf{Input (qubits)} & \textbf{Output (qubits)} & \textbf{Gap (bits)}\\
\midrule
\multicolumn{6}{@{}l}{\color{cmppropframe}\bfseries Random constructions and existence bounds}\\[1pt]
Hastings~\cite{Has09} & pair & $\smin$ & large & large & $>0$\\
Fukuda et al.~\cite{FKM10} & pair & $\smin$ & $110$ & $16$ ($d=50\,000$) & $>0$\\
Belinschi et al.~\cite{BCN16} & pair & $\smin$ & large & $8$ ($d=183$) & $>0$\\
Collins and Parraud~\cite{CP22} & pair & $\smin$ & $181$ & $8$ ($d=184$) & $>0$\\
Leung et al.~\cite{LLNW26} & pair & $\smin$ & large & $8$ ($d=182$) & $>6.88\times10^{-4}$\\
Lovitz and Wu~\cite{LW26} & pair & $\smin$ & $386\,095$ & $8$ ($d=195$) & $>0$\\
Zhen et al.~\cite{ZZCW26b} & square & $\smin$ & large & $9$ ($d=320$) & $>2.05\times10^{-3}$\\
\midrule
\addlinespace[6pt]
\multicolumn{6}{@{}l}{\color{cmppropframe}\bfseries Deterministic constructions at fixed output dimension}\\[1pt]
Zhen et al.~\cite{ZZCW26a} & square & $\smin$ & $q$ & $26$ & $>1.31\times10^{-10}$\\
Zhen et al.~\cite{ZZCW26a} & square & $\chi$ & $q+52$ & $26$ & $>1.31\times10^{-10}$\\
Shou and Gorshkov~\cite{SG26} & square & $\smin$ & $\approx5.27\times10^{24}$ & $32$ & $>2.51\times10^{-10}$\\
Cheng et al.~\cite{CLW26} & square & $\smin$ & $8.71\times10^{23}$ & $27$ & $>0$\\
Zhen et al.~\cite{ZCW26} & square & $\smin$ & $37\,608\,898$ & $8$ & $>1.40\times10^{-3}$\\
Wu~\cite{Wu26} & square & $\smin$ & $50$ & $50$ or $17$ & $>5.77\times10^{-8}$\\
Wu~\cite{Wu26}, system & square & $\chi$ & $150$ & $50$ & $>5.77\times10^{-8}$\\
Wu~\cite{Wu26}, label & square & $\chi$ & $84$ & $17$ & $>5.77\times10^{-8}$\\[2pt]
\noalign{\kern-\belowrulesep
  \vbox to 0pt{\color{cmpcorback}\hrule width\linewidth
    height\dimexpr\arraystretch\normalbaselineskip+\belowrulesep+\aboverulesep\relax\vss}%
  \kern\belowrulesep}
\textbf{This work} & square & $\smin,\ \chi$ & $\mathbf{5}$ ($d=25$) &
 $\mathbf{5}$ ($d=30$) & $\mathbf{>0.00595714}$\\
\bottomrule
\end{tabular*}
\endgroup
\par\medskip
\begin{minipage}{\linewidth}
\small
For channels $\N,\M$ the gaps are $\smin(\N)+\smin(\M)-\smin(\N\otimes\M)$
and $\chi(\N\otimes\M)-\chi(\N)-\chi(\M)$. Bounds in nats are divided by
$\ln 2$ and rounded down. The sizes shown need not be minimal. The label \emph{large}
indicates an asymptotic result, and $q$ counts the input qubits for a
sufficiently large instance of \cite[Cor.~2.3]{ZZCW26a}.
\end{minipage}
\end{table}

\paragraph{Interpreting the dimensions.}
A small output can come at the cost of a large input.
For instance, the channel of Zhen et al.~\cite[Cor.~2.2]{ZCW26}
uses just eight output qubits but $37\,608\,898$ input qubits.
The Bell-state tests at output dimensions $183$ and $182$ require
sufficiently large inputs~\cite{BCN16,LLNW26}. At output dimension
$184$, input dimension $184\cdot10^{52}$ suffices~\cite[Thm.~4.3]{CP22}.
For the complementary channels of Fukuda et al.~\cite[Sec.~4.6]{FKM10}
and the channel of Cheng et al.~\cite[Eq.~(65)]{CLW26} with $27$ output
qubits, we use the numerical parameters reported by the authors.

\paragraph{From entropy to Holevo information.}
The covariant extension in \cite[Cor.~2.4]{ZZCW26a} preserves
the gap and adds two input qubits per output qubit. Wu retains either
the system or the error label, giving $50+2\cdot50=150$ or
$50+2\cdot17=84$ input qubits~\cite[Cor.~1]{Wu26}. For our channel $\Phi$, the outputs
of a Weyl orbit already average to the maximally mixed state. No
extension is needed, so five input qubits and five output qubits
suffice for both violations.

\Needspace{5\baselineskip}
\section{The channel construction}\label{construction}

The channel $\Phi$ has six equally likely branches. In each branch,
a unitary maps the input $\HH=\C^5\otimes\C^5$ to two five-dimensional
registers $B$ and $E$. The channel discards $E$ and returns $B$ together
with a six-dimensional classical register $T$ identifying the branch.

\paragraph{The six flags.}
Each branch carries a flag $t=(a,b)\in\F_5^2$. We choose the flags
on a single level set of the quadratic form $Q(a,b)=a^2-2b^2$, namely
\begin{align}
 \flagset=\{t=(a,b)\in\F_5^2:Q(t)=2\}
         =\{(0,\pm2),(\pm2,\pm1)\}.
 \label{flags}
\end{align}
The signs in $(\pm2,\pm1)$ are independent. This conic gives the branches
a cyclic symmetry and allows a single entangled input to yield the same
conditional spectrum for all $36$ flag pairs.

\paragraph{The branch unitaries.}
We use the position basis $\{\ket{x,y}:x,y\in\F_5\}$ of $\HH$ and set
$\omega=e^{2\pi\ii/5}$. We compute all position labels and phase exponents in
$\F_5$. For $t=(a,b)$ we first apply a matrix $\mathsf F_t$ to the second
input register. Its phase exponent and transition amplitude from
$\ket y$ to $\ket j$ are
\begin{subequations}
\begin{align}
 q_t(y,j)&=ay^2+byj+2aj^2,\qquad
 \mathsf F_t[j,y]=\frac{\omega^{q_t(y,j)}}{\sqrt5}
 =\omega^{ay^2}\cdot\frac{\omega^{byj}}{\sqrt5}\cdot \omega^{2aj^2}.
 \label{branch-kernel}
\end{align}
The parameter $a$ determines both quadratic phases. Since $b\ne0$ for
every flag, $y\mapsto by$ simply permutes the columns of the Fourier
matrix, so $\mathsf F_t$ is unitary. We then apply a fixed permutation
$P_0$ sending $(x,j)$ to $(p,e)=(2x-j,2(j-x))$, with inverse
$(x,j)=(p-2e,p+e)$. The resulting unitary acts as
\begin{align}
 U_t\ket{x,y}
 &=P_0(I\otimes\mathsf F_t)\ket{x,y}
 =\frac1{\sqrt5}\sum_{j\in\F_5}
   \omega^{q_t(y,j)}\ket{2x-j}_B\ket{2(j-x)}_E .
 \label{branch}
\end{align}
\end{subequations}

\paragraph{The flagged channel.}
Write $M_d$ for the complex $d\times d$ matrices. Tracing out $E$ gives
the branch channel $\Phi_t\colon M_{25}\to M_5$. The full channel
$\Phi\colon M_{25}\to M_{30}$ combines the six branches with equal weights
and orthogonal flags $\ket t_T$. Thus for $X\in M_{25}$,
\begin{align}
 \Phi_t(X)=\Tr_E(U_t X U_t^\dagger),\qquad
 \Phi(X)=\frac16\sum_{t\in\flagset}\pr t_T\otimes\Phi_t(X).
 \label{channel}
\end{align}

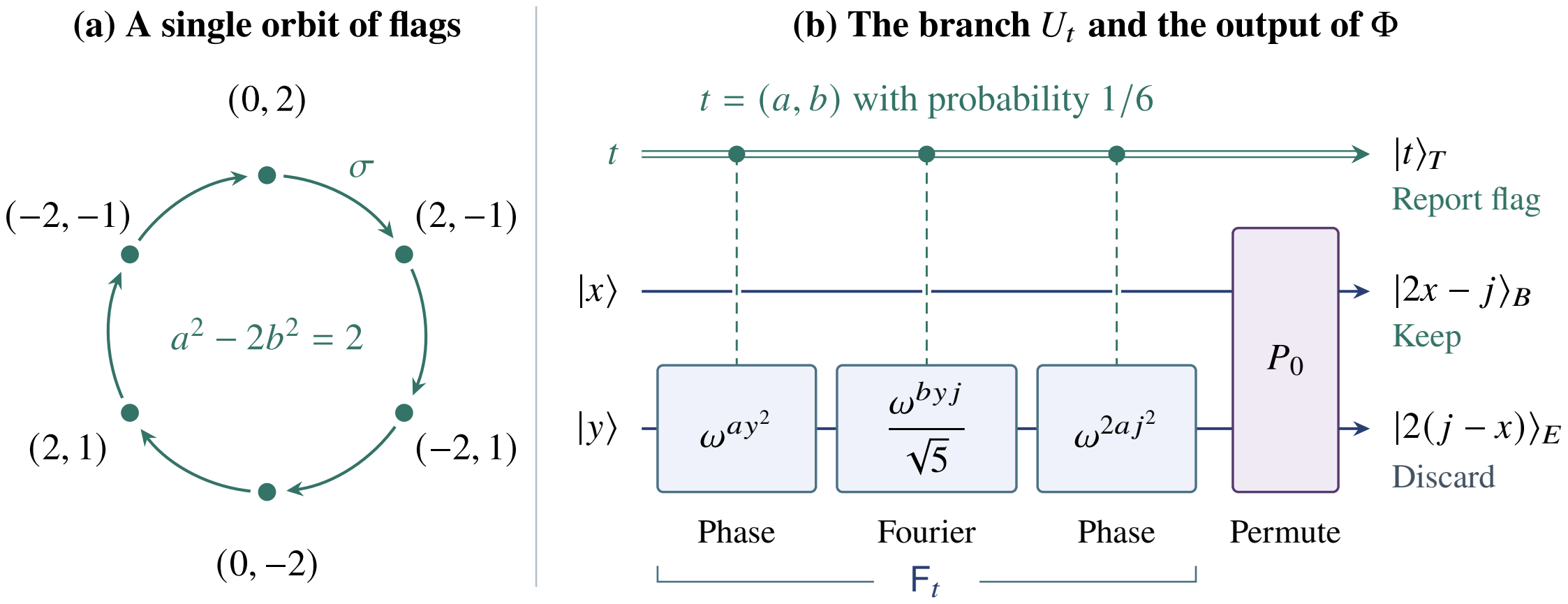
\begin{figure}[H]
\centering
\begin{tikzpicture}[x=1mm,y=1mm,font=\small,
 head/.style={font=\small\bfseries,inner sep=0pt},
 cycle edge/.style={draw=paperteal,line width=.8pt,-{Stealth[length=4.5pt,width=4pt]}},
 wire/.style={draw=cmppropframe,line width=.75pt},
 arrowwire/.style={wire,-{Stealth[length=4.5pt,width=4pt]}},
 gate/.style={draw=paperbluealt,fill=paperbluefill!75,rounded corners=1.5pt,
              line width=.65pt,minimum width=15mm,minimum height=12mm,inner sep=1pt},
 port/.style={inner sep=0pt,anchor=west},
 control/.style={draw=paperteal,densely dashed,line width=.55pt}]
\node[head] at (24.5,27) {(a) A single orbit of flags};
\node[head] at (103,27) {(b) The branch $U_t$ and the output of $\Phi$};
\draw[papergray!45,line width=.5pt] (50,-26)--(50,29);
\begin{scope}[shift={(24.5,-2)}]
 \foreach \angle/\aval/\bval in {90/0/2,30/2/-1,-30/-2/1,-90/0/-2,-150/2/1,150/-2/-1}{
   \draw[cycle edge] (\angle-6:15mm) arc[start angle=\angle-6,
       end angle=\angle-53,radius=15mm];
   \fill[paperteal] (\angle:15mm) circle[radius=.85mm];
   \node[inner sep=0pt] at ({21.8*cos(\angle)},{22*sin(\angle)}) {$(\aval,\bval)$};
 }
 \node[text=paperteal,inner sep=0pt] at (60:18mm) {$\sigma$};
 \node[text=paperteal,inner sep=0pt] at (0,0) {$a^2-2b^2=2$};
\end{scope}
\node[anchor=east,inner sep=0pt,text=paperteal] at (58,15) {$t$};
\node[inner sep=0pt,text=paperteal] at (87,20) {$t=(a,b)$ with probability $1/6$};
\draw[paperteal,double,double distance=1.2pt,line width=.45pt,
      -{Stealth[length=5pt,width=5pt]}] (60,15)--(129,15);
\node[port] at (131,15) {$\ket t_T$};
\node[anchor=east,inner sep=0pt] at (58,2) {$\ket x$};
\node[anchor=east,inner sep=0pt] at (58,-11) {$\ket y$};
\draw[wire] (60,2)--(116,2);
\draw[wire] (60,-11)--(116,-11);
\foreach \pos in {69,87,105}{
  \draw[control,preaction={draw=white,solid,line width=2.4pt}] (\pos,15)--(\pos,-5);
  \fill[paperteal] (\pos,15) circle[radius=.8mm];
}
\node[gate] at (69,-11) {$\omega^{ay^2}$};
\node[gate,minimum width=17mm] at (87,-11) {$\dfrac{\omega^{byj}}{\sqrt5}$};
\node[gate] at (105,-11) {$\omega^{2aj^2}$};
\node[gate,draw=paperpurple,fill=paperpurplefill,
      minimum width=10mm,minimum height=25mm] at (121,-4.5) {$P_0$};
\foreach \pos/\name in {69/Phase,87/Fourier,105/Phase,121/Permute}
  \node[font=\footnotesize,inner sep=0pt] at (\pos,-20.7) {\name};
\draw[paperbluealt,line width=.5pt] (61.5,-24)--(61.5,-25.5)--(82,-25.5)
   (92,-25.5)--(112.5,-25.5)--(112.5,-24);
\node[inner sep=0pt,text=paperblue] at (87,-25.5) {$\mathsf F_t$};
\draw[arrowwire] (126,2)--(129,2);
\draw[arrowwire] (126,-11)--(129,-11);
\node[port] at (131,2) {$\ket{2x-j}_B$};
\node[port] at (131,-11) {$\ket{2(j-x)}_E$};
\node[port,font=\footnotesize,text=paperteal] at (131,10.5) {Report flag};
\node[port,font=\footnotesize,text=paperteal] at (131,-2.5) {Keep};
\node[port,font=\footnotesize,text=papergray!70!black] at (131,-15.5) {Discard};
\end{tikzpicture}
\caption{The six flags and the circuit for $\Phi$. In (a), the cyclic permutation $\sigma$ in \eqref{flagstep} sends
each flag to the next one clockwise. In (b), the dashed lines mark
the gates controlled by $t$. At $(0,2)$ both phase gates are identities.
At $(2,-1)$ the three factors in \eqref{branch-kernel} are
$\omega^{2y^2}$, $\omega^{-yj}/\sqrt5$ and $\omega^{-j^2}$.}
\label{fig:channel}
\end{figure}

\Needspace{10\baselineskip}
\paragraph{One unitary generates all six branches.}
A fixed unitary $C_1$ on the second input implements the clockwise
step $\sigma$ in \cref{fig:channel}(a). For $t=(a,b)$ and $k,y\in\F_5$,
we have
\begin{align}
 \sigma(a,b)=\left(\frac{a+2}{a+1},\frac{2b}{a+1}\right),
 \qquad C_1[k,y]=\frac{\omega^{k^2+ky+y^2}}{\sqrt5}.
 \label{flagstep}
\end{align}
Since $a\in\{0,\pm2\}$, the denominator $a+1$ never vanishes.
Iterating $\sigma$ from $(0,2)$ visits all six flags in the order shown.
Like $\mathsf F_t$, $C_1$ is a Fourier transform between two quadratic
phases. Applying $C_1$ before $U_t$ gives the next branch up to a global phase,
\begin{align}
 U_t(I\otimes C_1)=\varepsilon_a U_{\sigma(t)},\qquad
 \varepsilon_a=\frac1{\sqrt5}\sum_{k\in\F_5}\omega^{(a+1)k^2},
 \qquad |\varepsilon_a|=1.
 \label{branchcycle}
\end{align}
Indeed, completing the square in the exponent of $(\mathsf F_t C_1)[j,y]$ gives
\begin{align}
 q_t(k,j)+k^2+ky+y^2
 &=(a+1)\left(k+\frac{bj+y}{2(a+1)}\right)^2+q_{\sigma(t)}(y,j).
 \label{cyclephase}
\end{align}
Here the choice of level in \eqref{flags} enters again. The coefficient
of $j^2$ left after completing the square is
$2a+b^2/(a+1)=2(a+2)/(a+1)$ precisely when $a^2-2b^2=2$.
Summing over $k$ gives $\mathsf F_t C_1=\varepsilon_a\mathsf F_{\sigma(t)}$,
and unitarity gives $|\varepsilon_a|=1$.

The phase in \eqref{branchcycle} cancels in the channel. Thus we can
draw $m$ uniformly from $\{0,\ldots,5\}$, apply $I\otimes C_1^m$ followed
by $U_{(0,2)}$, and return $B$ together with the flag $\sigma^m(0,2)$.
The same $C_1$ appears in the symmetry reduction in \cref{symmetry}.

\paragraph{The associated state.}
Copying the flag into a register $T'$ of the environment gives the
Stinespring isometry $V$ and the state $\gamma$ used throughout,
\begin{align}
 V\ket\psi=\frac1{\sqrt6}\sum_{t\in\flagset}\ket t_T\ket t_{T'}U_t\ket\psi,
 \qquad \gamma_{TB:T'E}=V\frac{I_{25}}{25}V^\dagger .
 \label{state}
\end{align}
We group the registers as $TB$ and $T'E$. Orthogonality of the flags
gives $V^\dagger V=I_{25}$ and $\Tr_{T'E}VXV^\dagger=\Phi(X)$.
In particular, $\gamma$ is the normalized projector onto a $25$-dimensional
subspace. Both marginals of $\gamma$ are maximally mixed, since
each $U_t$ sends the maximally mixed input to $I_B\otimes I_E/25$
and tracing out either flag removes the cross terms.

\paragraph{Five-qubit registers.}
To define a channel on the full $32$-dimensional input, take an
isometry $J:\C^{25}\to\C^{32}$ and preprocess by
$X\mapsto J^\dagger XJ+\Tr[(I-JJ^\dagger)X]\tau$ for any fixed
state $\tau$ on $\HH$. This map has the channel right inverse
$\rho\mapsto J\rho J^\dagger$. Embedding the output into $\C^{32}$
therefore preserves all attainable output ensembles up to an isometry,
even for entangled inputs at every blocklength.

\section{Reduction to min-output entropy}\label{reduction}

\begingroup
\setlength{\abovedisplayskip}{5pt}
\setlength{\belowdisplayskip}{5pt}
We measure all entropies in bits. For a probability vector $x$, write
$S(x)=-\sum_i x_i\log_2 x_i$ with $0\log_2 0=0$. For a state $\rho$,
$S(\rho)=-\Tr(\rho\log_2\rho)=S(\spec(\rho))$.
The one-shot Holevo information of a channel $\N$ and the entanglement
of formation of a bipartite state $\rho_{AB}$ are
\begin{align}
 \chi(\N)&=\max_{\{p_i,\rho_i\}}
 \left[S\bigl(\N(\textstyle\sum_i p_i\rho_i)\bigr)
             -\sum_i p_i S(\N(\rho_i))\right],\nonumber\\
 \EF(\rho_{AB})&=\min_{\sum_i p_i\pr{\varphi_i}=\rho_{AB}}
       \sum_i p_i S\bigl(\Tr_B\pr{\varphi_i}\bigr).
\end{align}
For $\chi$ we optimize over finite ensembles and for $\EF$ over pure-state
decompositions. The minimum output entropy is 
\begin{align}
  \smin(\N)=\min_\rho S(\N(\rho)).
\end{align}
The output of $\Phi^{\otimes n}$ is a classical--quantum state with $6^n$
equally likely flags. The joint entropy theorem~\cite[Thm.~11.8(5)]{NC10}
therefore gives
\begin{align}
 \smin(\Phi^{\otimes n})=n\log_2 6+
 \min_{\|\psi\|=1}\frac1{6^n}\sum_{t_1,\ldots,t_n\in\flagset}
 S\bigl((\Phi_{t_1}\otimes\cdots\otimes\Phi_{t_n})(\pr\psi)\bigr).
 \label{flag-entropy}
\end{align}
By concavity it suffices to minimize over unit vectors $\psi\in\HH^{\otimes n}$, including entangled inputs.
\par\endgroup

\begin{boxproposition}\label{orbit}
For every positive integer $n$, with the cut $(TB)^n:(T'E)^n$,
\begin{align}
 n\log_2 30-\chi(\Phi^{\otimes n})=\smin(\Phi^{\otimes n})
   =\EF(\gamma^{\otimes n}).
 \label{identity}
\end{align}
\end{boxproposition}

\begin{proof}
The Weyl orbit of a minimizer in \eqref{flag-entropy} attains both
ensemble optima, as in the channel--state correspondence of Matsumoto,
Shimono and Winter~\cite{MSW04}.

For $r,s\in\F_5$, define the Weyl operator
$W_{r,s}\ket x=\omega^{s(x+r/2)}\ket{x+r}$. Let $\Weyl$ be the set of
$625$ tensor products $W_{r,s}\otimes W_{r',s'}$. Conjugation by $U_t$
takes each $W\in\Weyl$ to a product of unitaries on $B$ and $E$.
Indeed, a quadratic phase $\omega^{cx^2}$ sends the displacement
label $(r,s)$ to $(r,s+2cr)$, and the Fourier kernel
$\omega^{bjx}/\sqrt5$ sends it to $(-s/b,br)$. A linear permutation
of positions by $L$ sends shift and phase vectors to $Lr$ and
$L^{-\mathsf T}s$. Thus the spectrum in every branch is unchanged.

Averaging over phases removes off-diagonal entries and averaging over shifts equalizes the diagonal.
\begin{align}
 \frac1{625}\sum_{W\in\Weyl}WXW^\dagger=(\Tr X)\frac{I_{25}}{25},
 \qquad \Phi(I_{25}/25)=I_{30}/30 .
 \label{twirl}
\end{align}
Apply a uniformly random $W\in\Weyl$ independently to each input of
the minimizing state. By \eqref{twirl}, the average input is $I_{25^n}/25^n$
and the average output is $I_{30^n}/30^n$. Each signal attains the minimum
output entropy, so the ensemble reaches the upper bound
$n\log_2 30-\smin(\Phi^{\otimes n})$ on $\chi(\Phi^{\otimes n})$.

Applying $V^{\otimes n}$ to this orbit decomposes $\gamma^{\otimes n}$.
Conversely, $\gamma^{\otimes n}$ has zero weight on $(\ran V^{\otimes n})^\perp$,
so every pure state of positive weight in any decomposition lies in
$\ran V^{\otimes n}$. Its entanglement is the output entropy of the
corresponding pure input, hence at least $\smin(\Phi^{\otimes n})$.
Every state in the orbit decomposition attains this bound.
\end{proof}

Subtracting the $n=2$ case of \eqref{identity} from twice the $n=1$ case
shows that the three gaps below coincide. The two-use upper bound in
\secref{two} and the one-use lower bound in \secref{one} yield our main result.

\begin{boxtheorem}[Main]\label{thm}
For the channel $\Phi\colon M_{25}\to M_{30}$ in \eqref{channel}
and the state $\gamma$ on $\C^{30}\otimes\C^{30}$ in \eqref{state},
\begin{align}
 \GAP&:=\chi(\Phi^{\otimes2})-2\chi(\Phi)
 =2\EF(\gamma)-\EF(\gamma^{\otimes2})
 =2\smin(\Phi)-\smin(\Phi^{\otimes2})\nonumber\\
 &>\frac5{22}\log_2 e-\log_2(5/4)>0.00595714\ \text{bits}.
 \label{gap}
\end{align}
\end{boxtheorem}

\section{Two-use upper bound}\label{two}

To bound $\smin(\Phi^{\otimes2})$ from above, we seek a single input whose conditional
output has entropy $\log_2 5$ for every pair of flags. The conic
in \eqref{flags} makes this possible.

\Needspace{8\baselineskip}
\begin{boxproposition}[Two-use upper bound]\label{bell}
The input
\begin{align}
 \ket\Psi=\frac15\sum_{x,y\in\F_5}\ket{y,2x}\otimes\ket{x,y}
 \label{signal}
\end{align}
has conditional output spectrum $(1/5,\ldots,1/5,0,\ldots,0)$
with five nonzero entries for every pair of branches. Hence
$\smin(\Phi^{\otimes2})\le 2\log_2 6+\log_2 5=\log_2 180$.
\end{boxproposition}

\begin{proof}
The map $(x,y)\mapsto(y,2x)$ is a permutation, so $\ket\Psi$ is maximally
entangled across the two inputs. For flags $t=(a,b)$ and $u=(a',b')$
write $v=(p,r)^{\mathsf T}$ for the retained positions and
$w=(e,f)^{\mathsf T}$ for the discarded positions. The inverse
permutation in \eqref{branch} fixes $y=p-2e$ and $x=r-2f$.
The amplitude of $(U_t\otimes U_u)\ket\Psi$ at $(v,w)$ is therefore
\begin{align}
  \frac1{25}\omega^{q_t(2r+f,p+e)+q_u(p-2e,r+f)}.
 \label{two-amplitude}
\end{align}
Terms depending only on $v$ or only on $w$ give diagonal unitaries
on the two sides of the cut. Removing them leaves the coefficient matrix
\begin{align}
 C_{v,w}=\frac1{25}\omega^{v^{\mathsf T}M w},
 \qquad M=\begin{pmatrix}a'-a&b+b'\\2(b-b')&-a-a'\end{pmatrix}.
 \label{mixed}
\end{align}
Both flags lie on the conic in \eqref{flags}, so
\begin{align}
 \det M=(a^2-2b^2)-({a'}^2-2{b'}^2)=Q(t)-Q(u)=0 .
 \label{det}
\end{align}
Since $b,b'\ne0$, the two off-diagonal entries cannot vanish
simultaneously. Hence $M$ has rank one, including when $t=u$.
Character orthogonality gives
\begin{align}
 (CC^\dagger)_{v,v'}=\frac1{625}\sum_{w\in\F_5^2}
 \omega^{(v-v')^{\mathsf T}Mw}
 =\frac1{25}\mathbf1_{\{v-v'\in\ker M^{\mathsf T}\}} .
 \label{two-gram}
\end{align}
The five cosets of the kernel give five $5\times5$ blocks with all entries
equal to $1/25$. Each block has a single nonzero eigenvalue $1/5$.
Each of the $36$ flag pairs has weight $1/36$, so the full output has
$180$ nonzero eigenvalues, all equal to $1/180$.
\end{proof}

\paragraph{Why this permutation?}
Keep the input \eqref{signal} fixed and replace the inverse of $P_0$
in both branches by $(p,e)\mapsto(p+ce,p+e)$, where $c\in\F_5$ and
$c\ne1$. The same expansion now gives a matrix $M_c$ in the mixed term
$v^{\mathsf T}M_c w$ with
$\det M_c=2c\bigl(Q(t)-Q(u)\bigr)+(1+c^2)(aa'-2bb')$.
Choosing $c=-2$ gives $1+c^2=0$ and $2c=1$, so the determinant reduces
to $Q(t)-Q(u)$ as in \eqref{det}.

\paragraph{An explicit ensemble for Holevo nonadditivity.}
We encode each of the $625$ equally likely messages $W\in\Weyl$ as
$(W\otimes I)\ket\Psi$, with $\ket\Psi$ as in \eqref{signal}.
By maximal entanglement and \eqref{twirl}, the average input is
$I_{625}/625$ and the average output is $I_{900}/900$.
Weyl covariance ensures that each signal has output entropy $\log_2 180$.
The ensemble thus achieves $\log_2 900-\log_2 180=\log_2 5$ bits of
Holevo information over two uses. By \eqref{identity} and \cref{single},
this exceeds twice the one-use optimum, so
$\chi(\Phi^{\otimes2})\ge\log_2 5>2\chi(\Phi)$.

\section{One-use lower bound}\label{one}

\subsection{From entropy to polynomial positivity}
By \eqref{flag-entropy}, the flag contributes $\log_2 6$ bits for every input.
It remains to prove that the mean of the six branch entropies exceeds
$\tfrac12\log_2 5$ for every pure input $\psi$.
Write $\Phi_t(\psi)=\Phi_t(\pr\psi)$ and let $\spec(\Phi_t(\psi))$
list its five eigenvalues, including zeros. For any fixed $t$, the
input $U_t^\dagger\ket{0,0}$ gives a pure output on that branch.
We obtain a positive lower bound on the mean by requiring
all six spectra to come from the \emph{same} input.

\paragraph{A lower bound for one spectrum.}
The power sums of a spectrum can be computed directly from the
output matrix. We therefore seek a lower bound on entropy in terms
of these moments. For a probability vector $x$, put
$p_j(x)=\sum_i x_i^j$. Define
\begin{align}
 P(x)=1014p_2(x)-1712p_3(x)+1067p_4(x)+742p_2(x)^2+330p_5(x)-1064p_2(x)p_3(x).
 \label{poly}
\end{align}

\begin{boxlemma}[Polynomial lower bound for entropy]\label{scalar}
For every probability vector $x$ of length five,
\begin{align}
 S(x)\ge 1+\frac{571/2-P(x)}{\kappa},\qquad \kappa=132\ln 2.
 \label{simplex}
\end{align}
Equality holds precisely at permutations of $(1/2,1/2,0,0,0)$.
\end{boxlemma}

The value $571/2$ is fixed by equality at $(1/2,1/2,0,0,0)$,
whose entropy is one bit. In \secref{entropy-bound} we reduce
\eqref{simplex} to ten line segments. On six of them it suffices to check
the endpoints. On each of the other four, a tangent line rules out a
negative interior minimum.

\paragraph{A bound on the average.}
For a fixed unit vector $\psi\in\HH$, the uniform average of the
polynomial $P$ in \eqref{poly} over the six branch output spectra is
\begin{align}
 \bar P(\psi):=\frac16\sum_{t\in\flagset}
 P\bigl(\spec(\Phi_t(\psi))\bigr).
 \label{mean-P}
\end{align}
Averaging \eqref{simplex} over the flags shows that the mean entropy is at least
$1+(571/2-\bar P(\psi))/\kappa$. For this lower bound to exceed
$\tfrac12\log_2 5$, the difference $571/2-\bar P(\psi)$ must exceed
$\kappa(\tfrac12\log_2 5-1)=66\ln(5/4)$. Since $66\ln(5/4)<15$
by \eqref{log}, we aim to prove $\bar P(\psi)<571/2-15=541/2$.

For each $t$, the input $U_t^\dagger\ket{0,0}$ gives
$P(1,0,0,0,0)=377>541/2$. The bound must therefore exploit the fact
that the six branches share a common input.

\begin{boxlemma}[Positivity for a common input, computer-assisted]\label{moment}
For every unit vector $\psi\in\HH$,
\begin{align}
 \frac{541}{2}-\bar P(\psi)>0.
 \label{target}
\end{align}
\end{boxlemma}

\paragraph{Why degree five?}
The identity $p_j(\spec(\Phi_t(\psi)))=\Tr(\Phi_t(\psi)^j)$
expresses the $j$th moment as a polynomial of degree $j$ in $\psi$
and $j$ in $\bar\psi$. Thus \eqref{target} asks for positivity of a
single polynomial on the unit sphere. For instance, we can evaluate $p_2p_3$
using two copies for the first trace and three for the second.
Every term in \eqref{poly} can be represented on five copies of $\psi$.

Five copies are particularly useful for this channel. Interchanging
two Weyl displacements introduces a fifth root of unity, so their
fifth tensor powers commute. In \secref{sos} we use the five-copy
representation to reduce \eqref{target} to a matrix inequality.
These commuting operators give the block decomposition used to
verify the inequality in \secref{verification}. The sum of squares
\eqref{sosid} then proves \cref{moment}.

\subsection{The one-use bound and the common gap}\label{common-gap}

\begin{boxproposition}[One-use lower bound]\label{single}
For the channel $\Phi$ in \eqref{channel},
\begin{align}
 \smin(\Phi)>\log_2 6+1+\frac5{44}\log_2 e .
 \label{one-bound}
\end{align}
\end{boxproposition}

\begin{proof}
The minimum in \eqref{flag-entropy} is attained by continuity on the compact
unit sphere. Fix a minimizing input $\psi$ for one use. Then
\begin{subequations}\label{one-use-chain}
\begin{align}
 \smin(\Phi)-\log_2 6
 &=\frac16\sum_{t\in\flagset} S\bigl(\spec(\Phi_t(\psi))\bigr)
 \label{mean-entropy}\\
 &\ge\frac16\sum_{t\in\flagset}
 \left(1+\frac{571/2-P\bigl(\spec(\Phi_t(\psi))\bigr)}{\kappa}\right)
 \label{average-polynomial}\\
 &=1+\frac{571/2-\bar P(\psi)}{\kappa}\label{mean-poly}\\
 &=1+\frac{15}{\kappa}+\frac{541/2-\bar P(\psi)}{\kappa}\label{split-poly}\\
 &>1+\frac{15}{\kappa}=1+\frac5{44}\log_2 e .
 \label{lower}
\end{align}
\end{subequations}
Each flag has probability $1/6$, giving \eqref{mean-entropy}.
For \eqref{average-polynomial}, we apply \cref{scalar} to
$\spec(\Phi_t(\psi))$ for each $t$ and average the six inequalities.
In \eqref{mean-poly} the constant term is unchanged because the
weights sum to one, and the six values of $P$ contribute their
mean $\bar P(\psi)$ with coefficient $-1/\kappa$.

Writing $571/2=15+541/2$ gives \eqref{split-poly}. Since the same
$\psi$ produces all six spectra, \cref{moment} makes the last
fraction strictly positive. Adding $\log_2 6$ to \eqref{lower}
gives \eqref{one-bound}.
\end{proof}

\begin{proof}[Proof of \cref{thm}]
Combining \cref{bell,single} gives
\begin{align}
 \GAP
 &=2\smin(\Phi)-\smin(\Phi^{\otimes2}) \nonumber\\
 &\ge 2\bigl(\smin(\Phi)-\log_2 6\bigr)-\log_2 5
 >2+\frac5{22}\log_2 e-\log_2 5 \nonumber\\
 &=\frac5{22}\log_2 e-\log_2(5/4)>0.00595714\ \text{bits}.
 \label{common-bound}
\end{align}
The equalities in \eqref{gap} follow from \eqref{identity} at $n=1,2$.
The second line of \eqref{common-bound} uses \cref{bell} and then \eqref{lower},
so the flag entropies cancel. For the last inequality we use the rational
function $\Lambda$ in \eqref{log} to obtain\footnote{For the rational lower
bound $p/q$ in \eqref{numerical-gap}, with $q>0$, the comparison reduces
to the integer inequality $10^8p>595\,714q$, avoiding any rounding error.}
\begin{align}
 \frac{5/22-\ln(5/4)}{\ln 2}
 \ge\frac{5/22-\Lambda(5/4)}{\Lambda(2)}
 =\frac{7\,183\,799\,712\,119}{1\,205\,913\,878\,216\,433}>0.00595714 .
 \label{numerical-gap}
\end{align}
The first inequality holds because $\ln(5/4)\le \Lambda(5/4)<5/22$ and $0<\ln 2\le \Lambda(2)$.
\end{proof}

\begin{boxcorollary}[Regularization]\label{regularization}
For the classical capacity $C$ and the entanglement cost $\EC$,
\begin{align}
 C(\Phi)-\chi(\Phi)=\EF(\gamma)-\EC(\gamma)
       \ge \GAP/2>0.00297857\ \text{bits per copy}.
 \label{regularized-gap}
\end{align}
\end{boxcorollary}

\begin{proof}
Dividing \eqref{identity} by $n$ and taking $n\to\infty$ gives
$C(\Phi)+\EC(\gamma)=\log_2 30$ by the regularization formulas for
$C$~\cite{Hol98,SW97} and $\EC$~\cite{HHT01}, respectively. Hence
\begin{align}
 \EF(\gamma)-\EC(\gamma)= C(\Phi)-\chi(\Phi)
 \ge \tfrac12\chi(\Phi^{\otimes2})-\chi(\Phi)=\tfrac12\GAP.
 \label{capacity-bound}
\end{align}
The equality on the left uses \eqref{identity} at $n=1$.
Repeating an optimal two-use ensemble gives the inequality.
The numerical bound follows from \eqref{common-bound}.
\end{proof}

\section[Proof of \texorpdfstring{\cref{scalar}}{Lemma \ref*{scalar}}]{Proof of \texorpdfstring{\cref{scalar}}{Lemma \ref*{scalar}}: a polynomial lower bound for entropy}\label{entropy-bound}

\subsection{Reduction to ten segments}
To prove \eqref{simplex}, we must show that
$F(x):=\kappa(S(x)-1)+P(x)-571/2$ is nonnegative on the probability
simplex. Since $F$ is continuous and the simplex is compact, a minimizer
exists. We show that \emph{the positive entries of any minimizer take
at most two distinct values}. Once their multiplicities are fixed,
normalization leaves at most one free parameter.

\paragraph{Varying three entries.}
Suppose a minimizer $x$ has three distinct positive entries $r,s,v$.
We fix the other two entries and vary the triple while keeping
$a_1=r+s+v$ and $a_2=rs+sv+vr$ fixed. This preserves both normalization
and the second power sum $p_2$, since $r^2+s^2+v^2=a_1^2-2a_2$.

To see why the product $w=rsv$ can vary in both directions, consider the factorization
\begin{align}
 (z-r)(z-s)(z-v)=z^3-a_1z^2+a_2z-w .
 \label{triple-cubic}
\end{align}
Since the three roots are simple and positive, they remain real and positive
when we replace $w$ by $w\pm\varepsilon$ for sufficiently small $\varepsilon>0$.
The coefficients of $z^2$ and $z$ are unchanged, so both triples have the
prescribed $a_1,a_2$. Denote the resulting probability vectors by $x^-$ and $x^+$.

\paragraph{The polynomial is affine in $w$.}
Write $m_j=r^j+s^j+v^j$, so $m_0=3$, $m_1=a_1$ and $m_2=a_1^2-2a_2$.
Multiplying \eqref{triple-cubic} by $z^{j-3}$ and summing over $z=r,s,v$ gives
\begin{align}
 m_j=a_1m_{j-1}-a_2m_{j-2}+w\,m_{j-3},\qquad j\ge3 .
 \label{triple-moments}
\end{align}
For $j=3,4,5$, the factor $m_{j-3}$ is constant. Applying \eqref{triple-moments}
successively shows that $m_3,m_4,m_5$ are affine in $w$. The other two entries
of $x$ are fixed, so the same holds for $p_3,p_4,p_5$. Since $p_2$ is constant,
$P$ in \eqref{poly} depends affinely on these three power sums and hence on $w$.

\paragraph{The entropy is strictly concave in $w$.}
To see how $w$ enters the entropy, we use the identity
\begin{align}
 S(x)=\int_0^\infty\log_2\frac{\prod_{i=1}^5(u+x_i)}{u^4(u+1)}\,du .
 \label{integral}
\end{align}
Indeed, with $f(y)=y\log_2y$ and $f(0)=0$, the antiderivative
$\sum_i f(u+x_i)-4f(u)-f(u+1)$ equals $-S(x)$ at zero and tends to
zero at infinity since $\sum_i x_i=1$.

For $u>0$, the product $(u+r)(u+s)(u+v)=u^3+a_1u^2+a_2u+w$ is the only
factor that varies. Its logarithm is strictly concave in $w$, so the same
holds for $S$. Since $P$ is affine and $\kappa>0$, $F$ is strictly concave
in $w$. Applying the midpoint inequality to $w-\varepsilon$ and $w+\varepsilon$ gives
\begin{align}
 \min\{F(x^-),F(x^+)\}\le\frac{F(x^-)+F(x^+)}{2}<F(x).
 \label{triple-contradiction}
\end{align}
Thus at least one perturbation lowers $F$, contradicting the minimality of $x$.

\paragraph{Counting the segments.}
Suppose the $n$ positive entries of a minimizer take two values $x_+>x_-$.
By symmetry we may list the $a$ copies of $x_+$ first, followed by the
$b=n-a$ copies of $x_-$ and $5-n$ zeros.
Since $ax_++bx_-=1$, we can parametrize the segment by $t=1-nx_-$, giving
\begin{align}
 x_+(t)=\frac{a+bt}{an},\qquad x_-(t)=\frac{1-t}{n},\qquad
 0\le t\le1,\qquad 1\le a<n\le5 .
 \label{seg}
\end{align}
The endpoints $t=0$ and $t=1$ are uniform on the first $n$ and the first
$a$ entries, respectively. They cover all spectra with a single distinct
positive value. For example, the segment $(n,a)=(5,2)$ joins
$(1/5,\ldots,1/5)$ to the equality case $(1/2,1/2,0,0,0)$ of \cref{scalar}.
For each $n=2,3,4,5$ there are $n-1$ choices of $a$. It therefore suffices
to prove $F\ge0$ on these $1+2+3+4=10$ segments.

\subsection{Curvature and four tangent lines}\label{tangents}
Fix a segment $(n,a)$ in \eqref{seg} and write $S(t)$, $P(t)$ and $F(t)$
for the corresponding functions of $t$. Our first task is to locate
the intervals on which $F$ can attain a minimum. On six segments the
curvature forces the minimum to occur at an endpoint. On each of the
other four, we use a single tangent line $T_c(t)=F(c)+(t-c)F'(c)$ to
prove positivity wherever an interior minimum can occur.

\paragraph{A polynomial test for convexity.}
At $t=0$ the $n$ positive entries are equal and their derivatives sum to
zero, so symmetry gives $F'(0)=0$. Differentiating twice eliminates the
logarithms in the entropy. Since $x_\pm$ are affine, for $0<t<1$ we have
\begin{align}
 \kappa S''(t)
 &=-132\left(a\frac{(x_+')^2}{x_+}+b\frac{(x_-')^2}{x_-}\right)
 =-\frac{132b}{(1-t)(a+bt)}, \label{segment-entropy}\\
 D(t)&:=(1-t)(a+bt)F''(t)=(1-t)(a+bt)P''(t)-132b .
 \label{curvature}
\end{align}
The factor $(1-t)(a+bt)$ is positive, so $D$ and $F''$ have the same sign.
Since $p_j=ax_+^j+bx_-^j$, $P$ has degree at most five. Thus \eqref{curvature}
extends $D$ to a polynomial of degree at most five with $D(1)=-132b$.

The substitution $t=z/(1+z)$ maps $z>0$ onto $(0,1)$. Thus the zeros
of $D$ in $(0,1)$ correspond to the positive roots of the polynomial
$(1+z)^5D(z/(1+z))$. By Descartes' rule of signs, the number of sign
changes in its coefficients bounds the number of these roots, counted
with multiplicity. We combine this upper bound with sign tests on $D$
to determine the successive signs of $F''$ in \cref{tab:curvature}.
\begin{table}[H]
\centering
\caption{Coefficient signs in ascending powers of $z$, the resulting root bound,
and the signs of $F''$ as $t$ increases. The last two columns give the
tangency point $c$ and a lower bound $B_{n,a}$ on $10^6\min\{T_c(1/5),T_c(1)\}$.}
\label{tab:curvature}
\small
\begin{tabular*}{\linewidth}{@{\extracolsep{\fill}}lccccr@{}}
\toprule
$(n,a)$ & Coefficient signs & Root bound & Signs of $F''$ & $c$ & $B_{n,a}$\\
\midrule
$(2,1),(4,2),(4,3),(5,3)$ & $+\,+\,+\,+\,+\,-$ & 1 & $+\,-$ & --- & ---\\
$(5,2),(5,4)$ & $+\,+\,+\,+\,-\,-$ & 1 & $+\,-$ & --- & ---\\
\midrule
$(3,1)$ & $-\,-\,+\,+\,-\,-$ & 2 & $-\,+\,-$ & $4223/10000$ & $1\,050$\\
$(3,2)$ & $-\,-\,+\,+\,+\,-$ & 2 & $-\,+\,-$ & $1/3$ & $312\,964$\\
$(4,1)$ & $+\,-\,-\,+\,-\,-$ & 3 & $+\,-\,+\,-$ & $1/3$ & $4\,205$\\
$(5,1)$ & $+\,-\,-\,+\,-\,-$ & 3 & $+\,-\,+\,-$ & $1/3$ & $788\,593$\\
\bottomrule
\end{tabular*}
\end{table}

\paragraph{Six segments with endpoint minima.}
For the six pairs in the first two rows of \cref{tab:curvature},
$D(0)>0>D(1)$ and the root bound is one. Let $r$ be the unique zero of $D$
in $(0,1)$. On $[0,r]$, $F$ is strictly convex and $F'(0)=0$, so
$F$ increases and $F(r)>F(0)$. On $[r,1]$, $F$ is concave, so its
minimum is $\min\{F(r),F(1)\}$. The minimum on the whole segment
is therefore $\min\{F(0),F(1)\}$.

\paragraph{Four segments with a possible interior minimum.}
Set $\ell=1/5$ and take $c$ from the corresponding row of
\cref{tab:curvature}. Substitution in \eqref{curvature} gives
$D(\ell)<0<D(c)$ and $D(1)<0$. Thus $D$ has a root in each of
$(\ell,c)$ and $(c,1)$. For $(3,1)$ and $(3,2)$, these two roots meet
the upper bound. For $(4,1)$ and $(5,1)$, $D(0)>0$ forces a third
root in $(0,\ell)$, again meeting the bound. All these roots are
therefore simple, giving the signs of $F''$ in the fourth column.

A minimum cannot occur inside a strictly concave interval. At a change
of curvature, $F'$ has a strict local extremum and hence cannot change
sign there. For $(4,1)$ and $(5,1)$ we can also exclude the first convex
interval because $F'(0)=0$ and $F$ increases there. Thus on all four
segments an interior minimum can occur only on the convex interval
containing $c$, which lies entirely inside $(\ell,1)$.

\Needspace{11\baselineskip}
\paragraph{Bounding an interior minimum.}
On the convex interval containing $c$, the tangent line at $c$ gives
$F(t)\ge T_c(t)$. Since $x_\pm(t)=x_\pm(c)+(t-c)x_\pm'(c)$ and
$ax_+'+bx_-'=0$, the tangent simplifies to
\begin{align}
 T_c(t)=P(c)+(t-c)P'(c)-571/2
 -132\bigl[ax_+(t)\ln(2x_+(c))+bx_-(t)\ln(2x_-(c))\bigr].
 \label{tangent}
\end{align}
We need the tangent bound only on this convex interval. The line itself
is affine on all of $[\ell,1]$, so for any interior minimizer $t_*$ we obtain
\begin{align}
 F(t_*)\ge T_c(t_*)\ge\min\{T_c(\ell),T_c(1)\}\ge B_{n,a}/10^6>1/1000 .
 \label{tangent-bound}
\end{align}
The last column of \cref{tab:curvature} gives the final two inequalities
without solving $F'(t)=0$.

\paragraph{Checking the bounds exactly.}
At a uniform endpoint of rank $m$, we have $p_j=m^{1-j}$, so \eqref{poly} gives
\begin{align}
 F=\frac{1014}{m}-\frac{970}{m^2}+\frac{3}{m^3}+\frac{330}{m^4}
   -\frac{571}{2}-132\ln(2/m).
 \label{uniform-value}
\end{align}
In both \eqref{tangent} and \eqref{uniform-value}, each logarithm has a
nonpositive coefficient. We obtain rational lower bounds by replacing
each logarithm with the upper bound
\begin{align}
 \ln y\le \Lambda(y):=2\sum_{k=0}^5\frac{z^{2k+1}}{2k+1}+\frac{z^{12}}{16},
 \qquad z=\frac{y-1}{y+1},\qquad 0<y\le2 .
 \label{log}
\end{align}
Indeed, $\Lambda(y)-\ln y$ vanishes at $z=0$ and its derivative in $z$ is
$z^{11}(1-3z)(3+z)/(4(1-z^2))$, which has the sign of $z$ on $(-1,1/3)$.
The difference therefore attains its minimum at $z=0$.

To obtain $B_{n,a}$, substitute $\Lambda$ for $\ln$ in \eqref{tangent},
evaluate at $t=\ell,1$, and take the floor of $10^6$ times the smaller
value. The smallest of the four integers is $B_{3,1}=1050$, which proves
\eqref{tangent-bound}. The same substitution in \eqref{uniform-value} gives
$F\ge1662/10^6>1/1000$ for $m=1,3,4,5$. For $m=2$ we have $\ln(2/m)=0$
and $F=0$ exactly. Thus \eqref{simplex} holds with equality only at
permutations of $(1/2,1/2,0,0,0)$.

All entries in \cref{tab:curvature} and the endpoint bounds can be checked
by elementary rational arithmetic. For convenience, the script
\texttt{elementary.py} in~\cite{Fan26} automates these calculations.

\section[Proof of \texorpdfstring{\cref{moment}}{Lemma \ref*{moment}}]{Proof of \texorpdfstring{\cref{moment}}{Lemma \ref*{moment}}: a sum-of-squares certificate}\label{sos}

We first express $\bar P(\psi)$ as an expectation on five copies of $\psi$
and reduce \eqref{target} to the matrix inequality in \cref{finite}.
After verifying this inequality on $25$ representative blocks,
we write $541/2-\bar P(\psi)$ as a sum of two squared norms and
show that the first is strictly positive for every unit vector $\psi$.

\subsection{From moments to permutations}
Multiplying each degree-$d$ monomial in \eqref{poly} by $p_1^{5-d}=1$
gives degree five in both $\psi$ and $\bar\psi$. The five copies represent
the polynomial. The communication scheme still uses the channel twice.

For a permutation $\pi$ of five letters, let $\mathsf P_\pi$ send the retained
positions $(z_i)_{i=1}^5$ to $(z_{\pi(i)})_{i=1}^5$ and fix the discarded
positions. On five identical copies, contracting the indices along a
cycle of length $j$ gives $\Tr(\Phi_t(\psi)^j)$. Disjoint cycles give a
product of traces. In the order of the monomials in \eqref{poly}, take
\begin{align}
 (\pi_i)_{i=1}^6&=\big((12),(123),(1234),(12)(34),(12345),(12)(345)\big),\nonumber\\
 (c_i)_{i=1}^6&=(1014,-1712,1067,742,330,-1064).
 \label{cycles}
\end{align}
For example, $(12)(345)$ gives $p_2p_3$. With
$\herm(X)=(X+X^\dagger)/2$, define
\begin{align}
 A=\frac16\sum_{t\in\flagset}(U_t^{\otimes5})^\dagger
      \left(\sum_i c_i\herm(\mathsf P_{\pi_i})\right) U_t^{\otimes5}.
 \label{A}
\end{align}
The cycle expectations are real, so for every unit vector $\psi$,
\begin{align}
 \bar P(\psi)=\frac16\sum_{t\in\flagset}P\bigl(\spec(\Phi_t(\psi))\bigr)
   =\bra{\psi^{\otimes5}} A\ket{\psi^{\otimes5}}.
 \label{expect}
\end{align}

\subsection{Verification of the finite certificate}\label{verification}
Let $\Pi$ project orthogonally onto $\Sym^5(\HH)$ and let $\Gamma$ denote
transposition on the fifth copy in the position basis. We identify
$\overline{\HH}$ with $\HH$ in this basis and extend operators on
$\mathcal K=\Sym^4(\HH)\otimes\overline{\HH}$ by zero.
\begin{boxproposition}[Finite certificate]\label{finite}
The operator $Y$ specified in \eqref{Y} by the supplied integer
factors is positive semidefinite and satisfies
\begin{align}
 \mathcal R:=\Pi\left(\frac{541}{2}I-A-132Y^\Gamma\right)\Pi
          \succeq 9\cdot10^{-5}\Pi .
 \label{cert}
\end{align}
\end{boxproposition}

\paragraph{Why the partial transpose helps.}
By \eqref{expect}, we need $(541/2)I-A$ to have positive expectation
only on vectors $\psi^{\otimes5}$. For any $Y\succeq0$ on $\mathcal K$,
we have
\begin{align}
 \bra{\psi^{\otimes5}}Y^\Gamma\ket{\psi^{\otimes5}}
   =\bra{\psi^{\otimes4}\otimes\bar\psi}Y
               \ket{\psi^{\otimes4}\otimes\bar\psi}\ge0.
 \label{pt-expectation}
\end{align}
The equality follows by moving the transpose onto the last rank-one
projector. Thus even if $Y^\Gamma$ has negative eigenvalues, subtracting
$132Y^\Gamma$ can only decrease the expectation on these vectors.
It suffices to bound the resulting form from below on $\Sym^5(\HH)$.

\begin{proof}
\Cref{app:blocks,app:witness} derive the block matrices in \eqref{compress}.
\Cref{app:check} bounds the residuals in \eqref{resid} by exact integer arithmetic.

Equation \eqref{Y} writes $Y$ as $I_{25}/5$ tensored with a sum of
positive rank-one operators, so $Y\succeq0$. By \cref{app:witness},
$Y^\Gamma$ has the same displacement and rotation symmetries as $A$.
We use these symmetries to verify \eqref{cert} on $25$ blocks.

\paragraph{Step 1. Reduce the dimension.}
On five copies the commutation phases of the Weyl operators cancel.
The resulting decomposition of the $118\,755$-dimensional space
$\Sym^5(\HH)$ consists of one sector of dimension $195$ and $624$
sectors of dimension $190$. Two independent rotations group the
characters into $25$ orbits. As proved in \cref{app:blocks}, it suffices
to take one representative $\alpha$ per orbit. For each representative
assemble the basis columns into $S_\alpha$ and set
\begin{align}
 T_\alpha=S_\alpha^\dagger S_\alpha,\qquad
 M_\alpha=S_\alpha^\dagger A S_\alpha,\qquad
 V_\alpha=S_\alpha^\dagger Y^\Gamma S_\alpha.
 \label{compress}
\end{align}
Since $\Pi S_\alpha=S_\alpha$, the residual form is
$\Delta_\alpha=S_\alpha^\dagger\mathcal R S_\alpha=(541/2)T_\alpha-M_\alpha-132V_\alpha$.
The columns are orthogonal but unnormalized, so $T_\alpha$ is diagonal
with $I\preceq T_\alpha\preceq120I$.
We must prove $\Delta_\alpha\succeq9\cdot10^{-5}T_\alpha$.

\paragraph{Step 2. Verify approximate factors exactly.}
For each block the certificate supplies two integer matrices
$L^{(0)},L^{(1)}$. Set $L_\alpha=2^{-40}(L^{(0)}+\omega L^{(1)})$ and
\begin{align}
 R_\alpha=\Delta_\alpha-10^{-4}T_\alpha-L_\alpha L_\alpha^\dagger,
 \qquad \Err=\sum_\alpha\hsn{R_\alpha}^2.
 \label{resid}
\end{align}
All entries are in $\mathbb Q(\omega,e^{\pi\ii/3})$.
\Cref{app:check} clears denominators by an integer $D$ and bounds
$\Err$ using a weighted field trace $N$. The calculation gives
\begin{align}
 2^{64}D^2\Err\le N,\qquad
 \left\lfloor N/D^2\right\rfloor=25\,058\,419<2^{30}.
 \label{shortresult}
\end{align}
Thus $\Err<2^{-34}<10^{-10}$. To verify \eqref{shortresult}, we compute
$N$ modulo $32$ primes directly from the supplied integer factors.
The product of the primes exceeds the a priori bound on $N$, so the Chinese
remainder theorem determines $N$ uniquely. We then check $N<2^{30}D^2$
by an exact integer comparison.

\paragraph{Step 3. Transfer the bound to the full space.}
For each representative $\alpha$,
\begin{align}
 \Delta_\alpha
   =L_\alpha L_\alpha^\dagger+10^{-4}T_\alpha+R_\alpha
   \succeq 10^{-4}T_\alpha-10^{-5}I
   \succeq 9\cdot10^{-5}T_\alpha .
 \label{transfer}
\end{align}
The first inequality uses $L_\alpha L_\alpha^\dagger\succeq0$ and
$\|R_\alpha\|_{\op}\le\hsn{R_\alpha}\le\sqrt{\Err}<10^{-5}$.
The second uses $T_\alpha\succeq I$.
Thus \eqref{transfer} proves \eqref{cert} on the range of each $S_\alpha$.
Unitary equivalence within each orbit extends the bound to all
$625$ invariant sectors and hence to their orthogonal sum $\Sym^5(\HH)$.
Both sides of \eqref{cert} vanish on its orthogonal complement.
\end{proof}

\subsection{From the certificate to the sum of squares}\label{sum-of-squares}
\begin{proof}[Proof of \cref{moment}]
By \cref{finite}, both $\mathcal R$ and $Y$ are positive semidefinite.
Choose factorizations $\mathcal R=C^\dagger C$ and $Y=D_0^\dagger D_0$.
For every unit vector $\psi\in\HH$, we have
\begin{align}
 \frac{541}{2}-\bar P(\psi)
 &=\bra{\psi^{\otimes5}}\mathcal R\ket{\psi^{\otimes5}}
 +132\bra{\psi^{\otimes5}}Y^\Gamma\ket{\psi^{\otimes5}}\nonumber\\
 &=\|C\psi^{\otimes5}\|^2+
      132\|D_0(\psi^{\otimes4}\otimes\bar\psi)\|^2
 \ge 9\cdot10^{-5}>0.
 \label{sosid}
\end{align}
The first equality follows from \eqref{expect}, the definition of
$\mathcal R$ and $\Pi\psi^{\otimes5}=\psi^{\otimes5}$. The second uses
\eqref{pt-expectation} and the two factorizations. By \eqref{cert}, the first
squared norm is at least $9\cdot10^{-5}$, and the second is nonnegative.
This proves \eqref{target} for every common input $\psi$.
\end{proof}

\appendix
\addtocontents{toc}{\protect\columnbreak}
\paragraph{Overview of the appendices.}
We specify the matrices used to prove \cref{finite} independently
of the verification program. By symmetry, it suffices to verify
\eqref{cert} on $25$ representative blocks. \Cref{app:blocks}
constructs a basis $S_\alpha$ for each block and computes the Gram
matrix $T_\alpha$ and the channel term $M_\alpha$ in \eqref{compress}.
\Cref{app:witness} constructs $Y\succeq0$ and computes
$V_\alpha=S_\alpha^\dagger Y^\Gamma S_\alpha$ in the same basis.
\Cref{app:check} combines these matrices with the supplied factors $L_\alpha$ to prove
\eqref{shortresult} by exact integer arithmetic. Equation \eqref{transfer}
then gives the required lower bound on every block.

\section{Symmetry reduction of the certificate}\label[appendix]{app:blocks}

Parallel Weyl displacements split $\Sym^5(\HH)$ into $625$ invariant
subspaces of the compression $\Pi A\Pi$. Two independent rotations group
them into $25$ orbits of unitarily equivalent blocks. We compute $M_\alpha$
for one representative of each orbit and check the first entry of $M_0$
by hand in \cref{app:normalization}.

\subsection{Why there are only 25 blocks}\label{symmetry}

Recall $U_t=P_0(I\otimes \mathsf F_t)$ from \eqref{branch}.
The checker indexes the same six branches by
$(g,h)=(a/b,1/b)$, an involution of $\flagset$. For a column
$z=(r,s)^{\mathsf T}$ write $W_z=W_{r,s}$. Direct substitution gives
\begin{align}
 \mathsf F_t^\dagger W_z \mathsf F_t&=W_{L_t z},\qquad
 L_t=\begin{pmatrix}g&h\\h&3g\end{pmatrix},\nonumber\\
 U_t^\dagger(W_{r,3s}\otimes I)U_t&=W_z\otimes W_{G_t z},\qquad
 G_t=\begin{pmatrix}g&2h\\h&g\end{pmatrix}.
 \label{graph}
\end{align}
The second equality follows since $P_0$ pulls $W_{r,3s}$ back to
$W_{r,s}\otimes W_{r,2s}$.

For $s\in\F_5^\times$, define
\begin{align}
 C_s[i,j]=5^{-1/2}\omega^{s(i^2+ij+j^2)},\qquad
 R=\begin{pmatrix}3&4\\2&3\end{pmatrix}.
 \label{rot}
\end{align}
Direct calculation gives $C_1 W_z C_1^\dagger=W_{Rz}$.
The matrix $R$ preserves the form $x^2-2y^2$ and has order six.
Multiplication by $R$ permutes the six matrices $G_t$, all of
which commute with $R$. Thus independent rotations on the inputs
permute the retained matrix algebras in \eqref{graph}.
Two unitaries identifying the same retained algebra differ by
an output product unitary, since every automorphism of $M_5$ is inner
and the commutant of $M_5\otimes I$ is $I\otimes M_5$.
The permutations in \eqref{A} commute with five copies of such
a product. Hence $A$ commutes with parallel displacements and
independent parallel rotations. We impose the same symmetries on
$Y^\Gamma$. Since $\Pi$ commutes with every $U^{\otimes5}$, these
symmetries pass to $\Pi A\Pi$ and $\Pi Y^\Gamma\Pi$. No invariance of
$\Sym^5(\HH)$ under $A$ or $Y^\Gamma$ is needed.

\paragraph{Displacement sectors.}
On five copies the parallel displacements commute, since the
commutation phases are fifth roots of unity. Write $X=\F_5^2$,
$H_0=\{x\in\F_5^4:\sum_i x_i=0\}$ and $r=(r_1,\ldots,r_4)$
with $r_i\in X$ and $\sum_i r_i=0$. Equivalently, $r=(x,y)$
with $x,y\in H_0$. For $\alpha=(w,\ell)\in X^2$ take
\begin{align}
 \ket{r;\alpha}=\frac15\sum_{c\in X}\omega^{\ell\cdot c}
   \ket{r_1+c,r_2+c,r_3+c,r_4+c,c-w}.
 \label{basis}
\end{align}
This is a Fourier basis in the center $c$ of the first four positions.
In component $i$, a parallel $W_{u,v}$ has eigenvalue
$\omega^{-v w_i-u\ell_i}$, so the $625$ labels give distinct characters.

In each component the rotation separates into a relative-coordinate
unitary and $\overline{C_1}\otimes C_1$ on the center and last
position. This follows by expanding the quadratic phase in
\eqref{rot} and using $4=-1$ in $\F_5$.
In \eqref{basis}, the center and last position form a maximally entangled
pair with $W_{-w_i,\ell_i}$ acting on the second factor, up to phase.
Since $\overline{C_1}\otimes C_1$ fixes the undisplaced pair,
the label $(-w_i,\ell_i)$ transforms by $R$. Its orbits are the origin
and the four nonzero level sets of $x^2-2y^2$, each of size six,
as is seen by applying $R$ to one point on each level.
For $(w_i,\ell_i)$ choose the representatives
\begin{align}
 (0,0),\ (1,0),\ (0,2),\ (0,1),\ (2,0).
 \label{labels}
\end{align}
Taking all pairs produces the $25$ representatives. The second index
varies fastest in the files. There is one orbit of size one, eight
of size six and sixteen of size $36$, accounting for all $625$ characters.

\paragraph{Imposing permutation symmetry.}
Let $o(r)$ be the multiset of the four positions and $m_o$ its
number of orderings. There are $\binom{28}{4}/25=819$ centered
multisets, since a common translation centers any four positions
uniquely. Order them lexicographically after sorting the labels
$5x_i+y_i$ using residues from zero to four.

A symmetric vector in \eqref{basis} has amplitudes $f(o)$.
To move a position $z$ of $(r_1,\ldots,r_4,-w)$ to the last site,
subtract $d=w+z$ from the remaining four positions and call their
multiset $o'$. The change of center gives
\begin{align}
 f(o)=\omega^{\ell\cdot d} f(o').
 \label{move}
\end{align}
The five choices exhaust the equivalence class, since successive
changes add their center shifts. If two moves to its least member
give different phases, the class vanishes. Otherwise assign value
one to its least member and extend by \eqref{move}. These columns,
in order of their least members, give a matrix $E_\alpha$.
Let $S_\alpha$ be the same columns expanded in \eqref{basis}. Then
\begin{align}
 T_\alpha=S_\alpha^\dagger S_\alpha
 =E_\alpha^\dagger\diag(m_o)E_\alpha,\qquad
 I\preceq T_\alpha\preceq120I.
 \label{T}
\end{align}
Indeed, the supports are disjoint and contain at most $5\cdot4!$
ordered lists each. The number of columns is $195$ for the trivial
character and $190$ otherwise. For an independent count, each
nonidentity displacement has all fifth roots as eigenvalues with
multiplicity five. Its trace on $\Sym^5(\C^{25})$ is the coefficient
of $u^5$ in $(1-u^5)^{-5}$, namely five. Character orthogonality
and $\dim\Sym^5(\C^{25})=\binom{29}{5}=118755$ give the stated counts.

\begingroup
\setlength{\abovedisplayskip}{6pt plus 1pt minus 2pt}
\setlength{\belowdisplayskip}{6pt plus 1pt minus 2pt}
\subsection{The contribution from the channel}

In each block compute $M_\alpha=S_\alpha^\dagger A S_\alpha$
in two steps, following $U_t=P_0(I\otimes \mathsf F_t)$.

\paragraph{Fourier transform.}
The action of $\mathsf F_t$ on the second input sends $\alpha$ to
$\beta=(w',\ell')$, leaving component one unchanged and mapping
\begin{align}
 (w_2,\ell_2)\longmapsto(3gw_2+h\ell_2,\,hw_2+g\ell_2).
 \label{rotated-label}
\end{align}
On the center and last site the action is
$\overline{\mathsf F_t}\otimes \mathsf F_t$ since $4=-1$. By \eqref{graph}
this sends the maximally entangled vector of label $(-w_2,\ell_2)$
to the one of label $L_t^{-1}(-w_2,\ell_2)$ up to a common phase. For the $i$th surviving class, with least
member $(x,y)$ in sector $\beta$, put
\begin{align}
 B^t_{\beta\alpha}[i,j]
  =\sum_{k\in H_0}
   \omega^{a(k\cdot k+2y\cdot y)+b\,k\cdot y}E_\alpha[o(x,k),j].
 \label{relative-kernel}
\end{align}
The coefficient map is $B^t_{\beta\alpha}/\sqrt{125}$ up to that
phase, since $|H_0|=125$ and the amplitudes at the least members
are the coordinates in the new basis.

\paragraph{Permutation.}
Append $-w'$ to $r$ and let $p_i=2x_i-y_i$ be the five retained
positions. Put $\delta_i=p_{\pi(i)}-p_i$. The inverse of $P_0$
adds $\delta_i$ to both coordinates at site $i$.
As $\sum_i\delta_i=0$, the new center is $(\delta_5,\delta_5)$
and $r'_i=r_i+(\delta_i-\delta_5,\delta_i-\delta_5)$ for $i\le4$.
Thus the permutation sum has matrix elements
\begin{align}
 K_\beta[i,j]=\sum_\pi c_\pi\sum_r
  \overline{E_\beta[o(r),i]}\,
  \omega^{(\ell'_1+\ell'_2)\delta_5}E_\beta[o(r'),j],
 \label{permutation-kernel}
\end{align}
where $c_{\pi_i}=c_i$ and $r$ runs over all $125^2$ ordered lists.
Acting on amplitudes replaces a permutation by its inverse, which has
the same Hermitian part. Combining the two steps gives
\begin{align}
 M_\alpha=\frac1{750}\operatorname{Herm}
   \left(\sum_t (B^t_{\beta\alpha})^\dagger K_\beta B^t_{\beta\alpha}\right).
 \label{M}
\end{align}

\subsection[Checking the normalization]{Checking the normalization of the channel term}\label[appendix]{app:normalization}
We check the normalization in \eqref{M} by computing $M_0[0,0]$
directly from \eqref{A}.
For the trivial character $\alpha=0$, the first column of $S_0$
comes from four zero relative positions. Thus
\begin{align}
 \ket{\xi}=\frac15\sum_{c\in\F_5^2}\ket c^{\otimes5},
 \qquad T_0[0,0]=1 .
 \label{normalization-vector}
\end{align}
Write $X_{cd}=\Tr_E(U_t\ket c\bra d U_t^\dagger)$.
For $c=d$ we obtain $X_{cc}=I/5$ directly from \eqref{branch}.
For $c\ne d$, $5X_{cd}$ is a nonidentity Weyl displacement times
a fifth root of unity. Indeed, equating the two discarded positions
fixes the difference of the summation indices. The retained positions then
differ by the first-coordinate difference of $c,d$, and the phase
difference is affine in the summation index. When the first coordinates
agree, its slope is $b$ times the nonzero second-coordinate difference.
Each nonidentity Weyl displacement on $\C^5$ has the five distinct
fifth roots of unity as eigenvalues. It follows that $\Tr(X_{cd}^j)=0$ for $1\le j<5$ and
$\Tr(X_{cd}^5)=1/625$.

For each pair $(c,d)$ in the expansion of $\bra\xi A\ket\xi$, a permutation
with cycle lengths $j_1,\ldots,j_k$ contributes $\prod_i\Tr(X_{cd}^{j_i})$.
This product is $5^{k-5}$ for $c=d$. For $c\ne d$, only the $5$-cycle
survives. Summing its contribution over all $25^2$ pairs, including the
$25$ diagonal pairs, gives $25^2/(25\cdot625)=1/25$ after accounting for
the normalization in \eqref{normalization-vector}. Hence
\begin{align}
 M_0[0,0]=\bra{\xi} A\ket{\xi}
    =\frac{1014}{5}+\frac{-1712+742}{25}
     +\frac{1067-1064}{125}+\frac{330}{25}
    =\frac{22153}{125}.
 \label{normalization-value}
\end{align}
The factor $1500=6\cdot125\cdot2$ clears the denominators from the
branch average, the two Fourier factors and the Hermitian part in
\eqref{M}. Thus \eqref{normalization-value} gives $1500M_0[0,0]=265836$,
which the checker stores as $(265836,0,0,0,0)$ in powers of $\omega$.

\Needspace{8\baselineskip}
\section[Constructing the auxiliary operator]{Construction of the auxiliary positive operator}\label[appendix]{app:witness}

We construct $Y\succeq0$ so that $\Pi Y^\Gamma\Pi$ has the same
block decomposition as $\Pi A\Pi$. The rank-one terms in \eqref{Y} ensure
positivity, while orthogonal projections enforce the required symmetries.
The integer factors need not be unique. Once the arrays in
\texttt{witness.npz} are fixed, \eqref{Y} determines $Y$ exactly.

\subsection{Symmetries and integer factors}
For any displacement or rotation $U$ of \cref{symmetry}, let
$\widetilde U=U^{\otimes4}\otimes\bar U$. Transposing the last
factor gives the identity
\begin{align}
 (\widetilde U Y\widetilde U^\dagger)^\Gamma
   =U^{\otimes5}Y^\Gamma(U^{\otimes5})^\dagger .
 \label{twisted-action}
\end{align}
We arrange invariance under $\widetilde U$ before taking the transpose.
As in \eqref{basis}, let $c$ be the center of the first four positions.
Write the fifth position as $z$. In each component use the coordinates
\begin{align}
 u=(4c-z)/3,\qquad d=c-z,\qquad 4c^2-z^2=3u^2+2d^2 .
 \label{relative-change}
\end{align}
A displacement $W_{p,q}^{\otimes4}\otimes\overline{W_{p,q}}$
acts as $W_{p,3q}$ on $u$ and fixes $d$ and the relative list.
The quadratic identity and its polarization split
the rotation into $\mathcal C\otimes C_3\otimes C_2$ on the relative
list, $u$ and $d$, respectively, with
\begin{align}
 \mathcal C[x,y]=\omega^{x\cdot x+x\cdot y+y\cdot y}/\sqrt{125},
 \qquad x,y\in H_0 .
 \label{relative-fourier}
\end{align}

\paragraph{Rotation eigenspaces.}
Let $J$ denote reflection $x\mapsto-x$ and $\chi_5$ the quadratic character.
Completing the square in \eqref{rot} and using
$\sum_{i\in\F_5}\omega^{i^2}=\sqrt5$ gives
$C_s^2[i,j]=\chi_5(2s)\omega^{-s(i^2-ij+j^2)}/\sqrt5$ and
$C_s^3=\chi_5(2s)J$. In particular $C_2^3=J$.
Separating the center in $C_1^{\otimes4}=\mathcal C\otimes C_4$
gives $\mathcal C^3=-J$. For $U=\mathcal C,C_2$ the orthogonal
projection onto eigenvalue $\lambda$, $\lambda^6=1$, is
\begin{align}
 P_\lambda(U)=\tfrac16(I+\lambda^{-1}U+\lambda U^\dagger)
                           (I+\lambda^{-3}U^3).
 \label{project}
\end{align}
This is real because $U$ is symmetric and $U^3$ is real.

\paragraph{Data and scaling.}
The arrays \texttt{A}, \texttt{U} have sizes $819\times819$ and $5\times5$,
respectively. Array names in typewriter font refer to data, so
\texttt{A} is distinct from the moment operator $A$. File indices start at zero. Set $\eta=e^{\pi\ii/3}$ and read
$\texttt{codes}[j]=6s_j+t_j$ for $0\le j<819$.
Character indices are taken modulo six.
\begin{itemize}[leftmargin=1cm]
\item Extend column $j$ of $2^{-32}\texttt{A}$ to all orderings
of each multiset. Apply $P_{\eta^{s_j}}(\mathcal C)\otimes
P_{\eta^{t_j}}(\mathcal C)$ to obtain $F_j$.
The entries still depend only on the multiset since the kernels
commute with simultaneous permutations. Denote them by $F[o,j]$.
\item Set $\mathbf{u}_0=0$ and $\mathbf{u}_i=P_{-\eta^i}(C_2)
(2^{-32}\texttt{U}[\cdot,i-1])$ for $1\le i\le5$.
\item For $0\le S,T<6$ use array \texttt{G}$k$, $k=6S+T$.
Its rows are the indices $j$ with $s_j\ne S$ and $t_j\ne T$,
in increasing order. Insert zero rows elsewhere to form $G_{ST}$.
\end{itemize}
Define
\begin{align}
 g_{ST,\mu}&=2^{-20}\sum_j G_{ST}[j,\mu]\,
     F_j\otimes \mathbf{u}_{S-s_j}\otimes \mathbf{u}_{T-t_j},\nonumber\\
 Y&=\frac{I_{25,u}}5\otimes\sum_{S,T,\mu}\pr{g_{ST,\mu}}.
 \label{Y}
\end{align}
Here $\mu$ indexes the columns. Every summand of $g_{ST,\mu}$
has the same pair of rotation eigenvalues $(-\eta^S,-\eta^T)$.
Thus $Y$ is positive and has the required symmetries for any
integer data. No orthogonality of the stored factors is assumed.

\subsection{Computing the transposed blocks}
For one component, the normalized center and last-position vector
in \eqref{basis} is
\begin{align}
  \ket{\beta_{w,\ell}}=5^{-1/2}\sum_{c\in\F_5}
                \omega^{\ell c}\ket{c,c-w}.
 \label{bell-component}
\end{align}
In the $(u,d)$ coordinates its projector after transposing the last
position is $(I_{5,u}/5)\otimes J_{w,\ell}$, where
\begin{align}
 J_{w,\ell}[d,d']=\omega^{\ell(d-w)}\mathbf1_{\{d'=2w-d\}}.
 \label{bell-transpose}
\end{align}
Indeed the transposed entries satisfy $c-z'=c'-z=w$, whence
$u=u'$, $d+d'=2w$ and $c-c'=d-w$.
In two components the factor from the transposed projector is
$I_{25,u}/25$. Its trace against $I_{25,u}/5$ is $1/5$.
By $\Tr(X^\Gamma Z)=\Tr(X Z^\Gamma)$, we can apply
$J_{w_1,\ell_1}\otimes J_{w_2,\ell_2}$ to the two $d$ coordinates
in \eqref{Y}.

The overlap of a relative vector $F_j$ with a basis column is
a sum over multisets weighted by their numbers of orderings.
Since $F_j$ is real, this overlap uses the ordinary transpose.
Put $J_i=J_{w_i,\ell_i}$ and $Z_\alpha=F^{\mathsf T}\diag(m_o)E_\alpha$.
Moving the partial transpose onto matrix units between the sector
vectors yields
\begin{align}
 H_\alpha[j,k]&=\sum_{S,T}(G_{ST}G_{ST}^{\mathsf T})_{jk}
 \langle \mathbf{u}_{S-s_k},J_1\mathbf{u}_{S-s_j}\rangle
 \langle \mathbf{u}_{T-t_k},J_2\mathbf{u}_{T-t_j}\rangle,\nonumber\\
 V_\alpha&=S_\alpha^\dagger Y^\Gamma S_\alpha
     =\frac{Z_\alpha^\dagger H_\alpha Z_\alpha}{5\cdot2^{40}} .
 \label{V}
\end{align}
The reversed indices follow from
$\Tr(\ket{\mathbf{u}_i}\bra{\mathbf{u}_j}J)=\langle \mathbf{u}_j,J \mathbf{u}_i\rangle$.
Since the $\mathbf{u}_i$ are real, reversing the indices is equivalent
to using $J_{w,-\ell}$ in place of $J_{w,\ell}$, as in the checker.

\section{Exact verification of the certificate}\label[appendix]{app:check}

To justify \eqref{transfer}, it suffices to show that the total squared
error $\Err$ in \eqref{resid} is less than $10^{-10}$. After clearing
denominators, we use a weighted field trace to reduce this bound to
the integer comparison $N<2^{30}D^2$. We recover $N$ exactly from its
residues modulo $32$ primes.

\subsection{Clearing the denominators}
Use the representative order in \eqref{labels}. In \texttt{square.npz}
the two slices of \texttt{L}$k$ are $L^{(0)},L^{(1)}$ for representative
$k=0,\ldots,24$. Thus \eqref{resid} reads
\begin{align}
 R_\alpha&=\frac{2704999}{10000}\,T_\alpha-M_\alpha-132V_\alpha
            -2^{-80}(L^{(0)}+\omega L^{(1)})(L^{(0)}+\omega L^{(1)})^\dagger,\nonumber\\
 \Err&=\sum_\alpha\Tr R_\alpha^2 .
 \label{residual-scaled}
\end{align}
Here the matrices $R_\alpha$ are Hermitian. Their entries lie in the
degree-eight field $\mathbb Q(\omega,\eta)=\mathbb Q(e^{2\pi\ii/30})$,
where $\eta=e^{\pi\ii/3}$. For example, one can use the basis
$\omega^i\eta^j$ for $0\le i<4$ and $0\le j<2$, reducing products by
$1+\omega+\omega^2+\omega^3+\omega^4=0$ and $\eta^2-\eta+1=0$.
Thus all computations use rational arithmetic.

A common denominator
for the residuals is
\begin{align}
 D=5\cdot 2^{40}D_F^2D_U^4<2^{283},\qquad
 D_F=150^2\cdot2^{32},\qquad D_U=30\cdot2^{32}.
 \label{denominator}
\end{align}
Indeed $\sqrt5=1+2\omega+2\omega^{-1}$. Thus $1/\sqrt{125}=\sqrt5/25$
and $1/\sqrt5=\sqrt5/5$. Each relative projection in \eqref{project}
contributes a denominator dividing $150$ and each difference
projection contributes one dividing $30$. Now use \eqref{V} and
the fact that $1500,10^4,2^{80}$ divide $D$. Thus every entry of
$D R_\alpha$ is an algebraic integer.

\subsection{A positive weighted trace}
Every conjugate of the algebraic integer $Q=D^2\Err$ is nonnegative.
Each embedding of the cyclotomic field commutes with complex conjugation
and thus preserves the representation of $Q$ as a sum of squared moduli.
We can therefore bound $Q$ by a weighted sum of its conjugates.

For $k=1,\ldots,4$ let $\sigma_k$ fix $\eta$ and take
$\omega$ to $\omega^k$. Put
\begin{align}
 x=\omega\eta^{-1}+\omega^{-1}\eta=2\cos(\pi/15),\qquad
 f(x)=[x(x+1)(x+2)]^{16},\qquad
 N=\sum_{k=1}^4\sigma_k\bigl(f(x)Q\bigr).
 \label{trace}
\end{align}
The eight embeddings of the field are these four and their complex
conjugates. Thus $N$ is the field trace from the real subfield to
$\mathbb Q$ of an algebraic integer, so $N$ is an integer.
All four terms are nonnegative. At the desired embedding,
$x>\sqrt3$ gives $x(x+1)(x+2)>16$. Consequently
\begin{align}
 2^{64}D^2\Err\le N .
 \label{weight}
\end{align}
The weight suppresses the other three terms. Indeed,
the remaining values $2\cos((6k-5)\pi/15)$ lie in $[-2,1/4]$,
where $|x(x+1)(x+2)|<1$. This last bound follows by checking
the endpoints and the critical points $-1\pm1/\sqrt3$. For the supplied integer factors we find
\begin{align}
 \left\lfloor N/D^2\right\rfloor=25\,058\,419.
 \label{result}
\end{align}
In particular $N<2^{30}D^2$, giving the bound used in \eqref{shortresult}.
We describe how to verify the quotient next.

\subsection{Reconstruction by modular arithmetic}

\paragraph{An a priori bound.}
We verify $0\le N<2^{806}$ before computing any residues.
The checker first validates the array shapes and the following
bounds. The entries of \texttt{A}, \texttt{U} have modulus at most
$2^{32}$, those of $G_{ST}$ have modulus below $2^{22}$, and
$G_{ST}$ has at most $819$ columns. The entries of $L^{(0)},L^{(1)}$
have modulus at most $2^{50}$.

Under every embedding the projectors remain orthogonal and the
unitaries remain unitary. Thus $\|F_j\|\le125$ and
$\|\mathbf{u}_i\|\le\sqrt5$ by the dimensions of their input vectors.
Writing $|B|_{\max}$ for the largest entry modulus, \eqref{T}
and \eqref{V} give
\begin{align}
 |Z_\alpha|_{\max}&\le125\sqrt{120}<2^{11},&
 |H_\alpha|_{\max}&\le36\cdot819\cdot2^{44}\cdot25<2^{64},\nonumber\\
 |V_\alpha|_{\max}&\le819^2\,2^{86}/(5\cdot2^{40})<2^{64},&
 |M_\alpha|_{\max}&\le120\sum_i |c_i|.
 \label{entry-bounds}
\end{align}
As $|L_\alpha L_\alpha^\dagger|_{\max}\le195\cdot2^{22}$, we
have $|R_\alpha|_{\max}<2^{72}$. There are at most
$25\cdot195^2<2^{20}$ squared entries. Hence
$\sigma_k(Q)<2^{2\cdot283+20+144}=2^{730}$. Since $|\sigma_k(x)|\le2$,
we have
$N<4\cdot24^{16}\cdot2^{730}<2^{806}$.

\paragraph{Recovering the integer.}
Take the $32$ largest primes $p<2^{26}$ with $p=1\bmod30$.
Each exceeds $3\cdot2^{24}>2^{25.5}$, so their product exceeds
$2^{816}$. For each $p$, choose $a$ of order $30$ modulo $p$.
The checker tests primality by trial division and the order by
raising $a$ to $30$ and to $30/q$ for $q=2,3,5$.
The following three operations give $N\bmod p$.
\begin{enumerate}[leftmargin=*,nosep]
\item For each $k=1,2,3,4$ substitute $\omega=a^{6k}$ and
$\eta=a^5$ in the matrix formulas, replacing complex conjugates
of the roots by their inverses. In each substitution the image of
$\sqrt5$ is $1+2a^{6k}+2a^{-6k}$. It must be recomputed for each $k$.
\item Using \eqref{resid}, form the cleared matrices $D R_\alpha$
and sum $(D R_\alpha)_{ij}(D R_\alpha)_{ji}$ over all
$\alpha,i,j$ to obtain the image of $Q$.
\item Multiply each image by $f(x)$ at the same substitution and
sum the four results modulo $p$.
\end{enumerate}
The unique nonnegative Chinese remainder representative below the
product is $N$. Ordinary integer division gives \eqref{result}.
For example, the first and last primes and their residues are
\begin{align}
 (p_1,N\bmod p_1)&=(67108471,55217264),&
 (p_{32},N\bmod p_{32})&=(67104031,16067556).
 \label{residue-pair}
\end{align}
The file \texttt{data/residues.txt} lists all $32$ residues for comparison.
The full verification recomputes them independently.

\paragraph{Integer ranges.}
The unscaled Gram products have at most $819$ summands below
$2^{44}$ in modulus. Modular products accumulate at most $819$
terms below $2^{52}$ before reduction, and the trace is reduced
after each row. In \eqref{relative-kernel} and \eqref{permutation-kernel}
the sums of absolute integer coefficients per row of $B^t_{\beta\alpha}$
and $K_\beta$ are at most $125$ and $120\sum_i|c_i|$, respectively. A coefficient of the triple
product is bounded by $195\cdot125^2\cdot120\cdot5929<2^{42}$.
These estimates justify signed $64$-bit arithmetic even after
summing over the flags and adding the adjoint. The final
reconstruction uses arbitrary-precision integers.

\paragraph{Connection with the implementation.}
The module \texttt{geometry.py} uses $(g,h)=(a/b,1/b)$ to enumerate
the flags. Its relative Fourier kernel in \eqref{relative-kernel} agrees with
\eqref{branch-kernel}, since in $\F_5$
\begin{align}
 -\frac{3g\, k\cdot k-2k\cdot y+g\, y\cdot y}{2h}
   =a(k\cdot k+2y\cdot y)+b\,k\cdot y.
 \label{phase-check}
\end{align}
The module \texttt{verify.py} evaluates the projections in \eqref{project}
with denominators cleared. It uses the integer contractions in
\texttt{mod.cpp} for \eqref{M} and \eqref{V}. Finally,
\texttt{elementary.py} reconstructs $N$ and tests $N<2^{30}D^2$.

\par\endgroup

\phantomsection
\section*{Reproducibility and data availability}\label{reproduce}
\addcontentsline{toc}{section}{Reproducibility and data availability}
\noindent
The verification code and integer certificate for \cref{finite} are
available in the accompanying GitHub repository~\cite{Fan26}.
Clone the repository or extract the downloaded ZIP file. On 64-bit Linux
or macOS with Python 3.10 or later and a C++17 compiler, run the following
commands from the repository root to install NumPy and verify the
certificate. Leave Python assertions enabled.
\begin{center}\small
\begin{tabular}{@{}l@{}}
\verb|python3 -m pip install -r requirements.txt|\\
\verb|python3 run.py|
\end{tabular}
\end{center}
The program checks the $36$ branch pairs, the signs in \cref{tab:curvature},
the tangent and endpoint bounds in \secref{tangents}, and the rational
estimate in \eqref{numerical-gap}.
It verifies the SHA-256 digests below for the integer factors in
\texttt{data/}, recomputes all $32$ residues and recovers
$\lfloor N/D^2\rfloor=25\,058\,419$ in \eqref{result}. All checks use exact arithmetic.
\begin{center}\footnotesize\ttfamily
\begin{tabular}{@{}ll@{}}
witness.npz & 06f3511026980de782e8096035734aa3b269d782902c28e08cb3bd8fda3e8f62\\
square.npz  & e41b777f2d87bf2928444212e066b82f9bc0f6f45d01e12471d6c3efbbcedd93
\end{tabular}
\end{center}
The command \texttt{python3 run.py -{}-elementary} runs the elementary
checks using only the Python standard library. The option \texttt{-{}-quick}
also reconstructs $N$ from the recorded residues. Neither option verifies
the matrix inequality \eqref{cert}.

The command \texttt{python3 run.py -{}-rebuild} uses floating-point
arithmetic to find new candidate factors, rounds them to integers and
checks $N<2^{30}D^2$ exactly. It saves the verified files separately.
Different numerical bases can yield different factors and quotients.

\phantomsection
\section*{Acknowledgment}
\addcontentsline{toc}{section}{Acknowledgment}
K.F. acknowledges partial support from the National Natural Science
Foundation of China (Grants 92470113 and 12404569), the Shenzhen
Science and Technology Program (Grants QNXMB20250701091826036 and
JCYJ20240813113519025), the Shenzhen Fundamental Research Program
(Grant JCYJ20241202124023031), the Guangdong Provincial Quantum
Science Strategic Initiative (Grants GDZX2603008 and GDZX2503001),
and the General R\&D Projects of the 1+1+1 CUHK-CUHK(SZ)-GDST Joint
Collaboration Fund (Grant GRDP2025-022).

The author used ChatGPT-6.3 Astra (OpenAI) to explore channel constructions,
develop proof strategies, write the verification programs and prepare
the manuscript. The author is responsible for verifying the arguments,
the computational certificate and the contents of this paper.

\Needspace{5\baselineskip}
\phantomsection

\end{document}